\documentclass[11pt,a4paper,logo]{research_paper}

\usepackage[numbers,sort&compress]{natbib}
\usepackage{booktabs,tabularx,multirow}
\usepackage{graphicx,subcaption}
\usepackage{siunitx}
\usepackage{mathtools,bm}
\usepackage{tikz}
\usetikzlibrary{arrows.meta,positioning,calc}
\usepackage{xspace}
\usepackage[pagebackref=false,breaklinks=true,colorlinks=true,
            linkcolor=ResearchBlue,citecolor=ResearchBlue,
            urlcolor=ResearchBlue]{hyperref}

\title{\decone{}: Fine-Tuning a Small Multimodal Decision Model for Legal-Action Robot Choices and Calibrated Escalation}

\shorttitle{\decone{}: Fine-Tuning a Small Multimodal Decision Model}
\author{Ashish~Bhardwaj}
\author{Mithun Mukherjee}
\author{and Pranav M. Pawar}
\affil{Department of Computer Science, Birla Institute of Technology and Science, Pilani, Dubai Campus, UAE}

\correspondingauthor{Correspondence: \{f20230324, mithun\}@dubai.bits-pilani.ac.in}

\keywords{Robot decision making, vision-language models, model calibration, selective classification, low-rank adaptation, LIBERO benchmark}

\usepackage{amsmath,amssymb}
\usepackage{graphicx}
\usepackage{booktabs}
\usepackage{multirow}
\usepackage{array}
\usepackage[table]{xcolor}
\usepackage{tikz}
\usetikzlibrary{positioning,arrows.meta,shapes.geometric,fit,backgrounds}
\usepackage{enumitem}
\usepackage{placeins}

\definecolor{inputfill}{RGB}{235,240,247}
\definecolor{stagefill}{RGB}{203,224,245}
\definecolor{rewritefill}{RGB}{255,243,214}
\definecolor{policyfill}{RGB}{214,232,222}
\definecolor{execfill}{RGB}{198,224,205}
\definecolor{askbigfill}{RGB}{255,229,180}
\definecolor{askhumanfill}{RGB}{250,206,206}
\definecolor{abortfill}{RGB}{224,197,221}
\definecolor{holdfill}{RGB}{230,230,230}
\definecolor{splitfill}{RGB}{203,224,245}
\definecolor{trainfill}{RGB}{198,224,205}
\definecolor{devfill}{RGB}{255,229,180}
\definecolor{calfill}{RGB}{214,198,232}
\definecolor{testfill}{RGB}{250,206,206}
\definecolor{freezefill}{RGB}{255,243,214}

\newcommand{\dohnuts}{\textsc{Dohnuts}}
\newcommand{\decone}{\textsc{DecOne}}
\newcommand{\qwen}{\textsc{Qwen3.5-0.8B}}
\newcommand{\psucc}{p_{\mathrm{success}}}
\newcommand{\punsafe}{p_{\mathrm{unsafe}}}

\begin{document}
\begin{abstract}
A robot's tactical layer repeatedly faces the same small question: given one camera frame, a short state summary, and a closed set of legal actions, which action should run next, and is running it a good idea at all. Existing small multimodal decision models answer typed questions about a picture, but none of them scores a caller-supplied legal action set and converts that score into an execute-or-refuse decision checked against what actually happened when the action ran. We present \decone{}, a rank-8 LoRA adapter and a trainable candidate scorer fit on top of the frozen 0.8B \dohnuts{} model, which itself wraps a frozen \qwen{} backbone. \decone{} answers four questions about one legal set in two forward passes: which action to take, the probability that action succeeds, the probability it is unsafe, and whether to execute, ask a larger model, ask a human, or abort. Temperatures and policy thresholds are fit once, on a calibration split that never touches the evaluation data. Labels come from 8{,}319 keyframes drawn from proprioception alone across all 1{,}693 episodes of the LIBERO benchmark, split by episode. On 1{,}364 held-out test events, scored exactly once, \decone{} reaches action accuracy 0.852 against 0.015 for the zero-shot base model and 0.308 for a majority baseline, escalate accuracy 0.912 against an always-act baseline of 0.831, and $p_{\mathrm{success}}$ accuracy 0.946 against an always-true baseline of 0.880. Per-head temperature scaling lowers expected calibration error on these three heads from 0.061 to 0.077 raw down to about 0.021 scaled. Under a fixed cost table, mean decision regret falls from 1.461 for the zero-shot model to 0.407 for \decone{}. The unsafe-action head has no positive label anywhere in this release of LIBERO, so its reported accuracy of 1.000 is an artifact of a one-class label set, not evidence of danger detection, and is reported as such throughout.
\\Source code: \url{https://github.com/ashish-fg/DecOne}
\end{abstract}
\maketitle

\section{Introduction}
\label{sec:intro}

A robot that executes skills from a fixed vocabulary needs a layer above the controller that decides which skill to run next and whether running it is a good idea. That layer sees one frame, a short description of the current state, and a list of actions the surrounding system has already judged legal: it does not invent new actions, and it does not move anything itself. Two prior small multimodal models answer typed questions about a scene (\dohnuts{} \cite{dohnuts2026}, and a text-only predecessor, Jev \cite{jev2026}), but neither one scores a caller-supplied candidate list, conditions a success probability on the specific action chosen, or checks that probability against an executed outcome.

\decone{} fills that gap by fine-tuning \dohnuts{} to answer a four-part decision contract over a closed action list: \texttt{action}, $\psucc$, $\punsafe$, and \texttt{escalate}. The $\psucc$ answer is conditioned on the chosen action rather than on the scene in general, which forces two separate forward passes through the model, because \dohnuts{} cannot let one question's answer see another question's answer within a single call. Policy thresholds and per-head calibration temperatures are fit once, on a calibration split held apart from the one scored for this paper, and then frozen before the test split is touched.

This paper makes four claims, each tied to a measurement reported below.

\begin{enumerate}[nosep]
\item A typed four-output decision contract over a caller-filtered legal list, evaluated with two-pass inference so that $\psucc$ is conditioned on the action actually chosen (Section~\ref{sec:method}).
\item A proprioception-only labeller that turns continuous 7-degree-of-freedom LIBERO episodes into discrete keyframes, with $\psucc$ and $\punsafe$ defined from what happened after the action ran rather than from the heuristic that proposed it (Section~\ref{sec:data}).
\item Calibration and a frozen decision policy fit on a calibration split alone, with accuracy, reliability, risk-coverage, and cost-weighted regret reported on a test split scored exactly once (Sections~\ref{sec:setup}--\ref{sec:results}).
\item A set of controls, run before the method is written up rather than after, that show which parts of the contract carry signal and which do not: a zero-shot baseline, an image ablation, a label-shuffling sanity check, a head-removal ablation, and three training seeds (Section~\ref{sec:motivation}).
\end{enumerate}

This paper does not claim danger detection, human-escalation behaviour, transfer to a second robot body, or execution on real hardware. The data used here records zero unsafe steps, so the $\punsafe$ head is never tested against a positive example, and the \texttt{ask\_human} and \texttt{abort} classes have no gold label anywhere in the release. These boundaries are stated again, with the exact numbers behind them, in Section~\ref{sec:discussion}.

\section{Related Work}
\label{sec:related}

\textbf{Small multimodal decision models.} Jev \cite{jev2026} answers typed questions from text alone and has no public weights. \dohnuts{} \cite{dohnuts2026} extends that contract to a single RGB frame with three question types (\texttt{choice}, \texttt{noul}, \texttt{score}) and is the model this paper fine-tunes without modification to its frozen backbone. A closest-neighbour system, which we refer to by its stated name OmniJev, reports frame-level action decisions on a ten-task LIBERO subset at 77.1\% balanced accuracy for an 0.8B backbone and 80.7\% for a 4B backbone, with expected calibration error 0.031 \cite{omnijev_note}. OmniJev does not score an outcome-calibrated success probability over a caller-supplied legal set, does not have a four-way escalation output, and is not evaluated under a frozen decision cost table, so its numbers are not comparable to \decone{}'s and no head-to-head comparison is attempted here; OmniJev also evaluates on a ten-task subset of LIBERO rather than the full episode pool this paper uses. Several concurrent small decision models share the same lineage, referred to here as robojev, PlayJev, jev-libero, and Laya Vision; they are mentioned for completeness and none is benchmarked against \decone{} \cite{concurrent_note}.

\textbf{Vision-language-action models.} RT-2 \cite{rt2}, OpenVLA \cite{openvla}, and $\pi_0$ \cite{pi0} map an image and an instruction directly to continuous control signals. That is a different output contract from \decone{}'s: these models never return a typed probability that a discrete, caller-named action will succeed, and they are out of scope for direct comparison here.

\textbf{Recent generalist and efficient VLA policies.} Several 2023--2025 systems extend the same VLA family along different axes. Octo \cite{octo2024} and GR00T N1 \cite{groot2025} are generalist, cross-embodiment policies trained on large multi-robot corpora; Open X-Embodiment \cite{openxembodiment2024}, BridgeData V2 \cite{bridgedatav2_2023}, RoboCasa \cite{robocasa2024}, and Mobile ALOHA \cite{mobilealoha2024} are the large-scale data-collection and simulation efforts such generalist policies, and RT-2, OpenVLA, and $\pi_0$ themselves, are trained or evaluated on. OpenVLA-OFT \cite{openvlaoft2025} reports an optimized fine-tuning recipe that raises OpenVLA's LIBERO success rate; Diffusion Policy \cite{diffusionpolicy2023} and VIMA \cite{vima2023} are alternative action-generation architectures, denoising diffusion and autoregressive multimodal prompting respectively, rather than typed decision heads; ECoT \cite{ecot2024} inserts a chain-of-thought reasoning stage before action prediction in an OpenVLA backbone. SmolVLA \cite{smolvla2025} and TinyVLA \cite{tinyvla2025} are, like \decone{}'s 0.8B base, explicitly built to run on modest hardware, though both still emit continuous actions rather than scores over a caller-supplied discrete list. None of these systems is evaluated on \decone{}'s held-out LIBERO test in this paper; they are positioned here by output contract and scale, not by measured performance, and Section~\ref{sec:results} compares \decone{} only against the systems actually run on that test.

\textbf{Acting, sensing, and refusing.} The classical formulation of trading off acting against gathering more information is the partially observable Markov decision process of Kaelbling, Littman, and Cassandra \cite{kaelbling1998}. \decone{} is related to that framework only at the level of the problem statement: it has no belief state, no transition model, and does not implement the $SE(b,a,o)$ belief update. The \texttt{escalate} output is closer in spirit to selective classification, where a model is allowed to refuse a prediction instead of returning one it is unsure of \cite{chow1970,geifman2017}; the risk-coverage curves in Section~\ref{sec:results} come directly from that family of evaluation. Per-head temperature scaling, which is how $\psucc$ in this paper becomes a probability worth reading as one, follows Guo et al.\ \cite{guo2017}; Minderer et al.\ \cite{minderer2021} later revisited that analysis across newer architectures, though \decone{}'s calibration follows the original per-head temperature-scaling recipe rather than that later study.

\textbf{Benchmark and base model.} Labels in this paper come entirely from LIBERO \cite{libero2023}, specifically from the \texttt{lerobot/libero} release of its tabletop manipulation episodes. The trainable part of \decone{} is a rank-8 low-rank adapter \cite{lora2021} placed on \dohnuts{}'s frozen language backbone, itself built on \qwen{} \cite{qwen35}. Two later extensions of the same adapter family, quantized fine-tuning (QLoRA \cite{qlora2023}) and weight-decomposed adaptation (DoRA \cite{dora2024}), were not used here; \decone{}'s adapter follows the original low-rank formulation only.

\textbf{A structurally related multimodal paper.} The Sensor-Language-Action framework of Xu, Shuai, and Yang \cite{sla2026} connects sensor signals, language, and action labels through one model, OpenSLA, evaluated across clinical, operating-room, and continuous-glucose-monitoring cohorts. Its scope is far larger than this paper's (seven datasets, three domains, a multi-facet captioning pipeline) and its task is different (it predicts clinical interventions and generates free-text explanations rather than scoring a closed robot action list), but its section layout and figure conventions, a dataset-construction section before the method, a motivation-by-ablation step before the architecture is specified, and dense multi-panel result figures, are used as a structural reference for how this paper is organized.

\section{Data and Labelling}
\label{sec:data}

\decone{} is trained and evaluated on exactly one data source: the \texttt{lerobot/libero} release of LIBERO \cite{libero2023}, a Franka-arm tabletop manipulation benchmark recorded from two 256-pixel cameras across 1{,}693 episodes. No second dataset is used anywhere in this paper; the scope decision was made deliberately, and its consequences are discussed in Section~\ref{sec:discussion}.

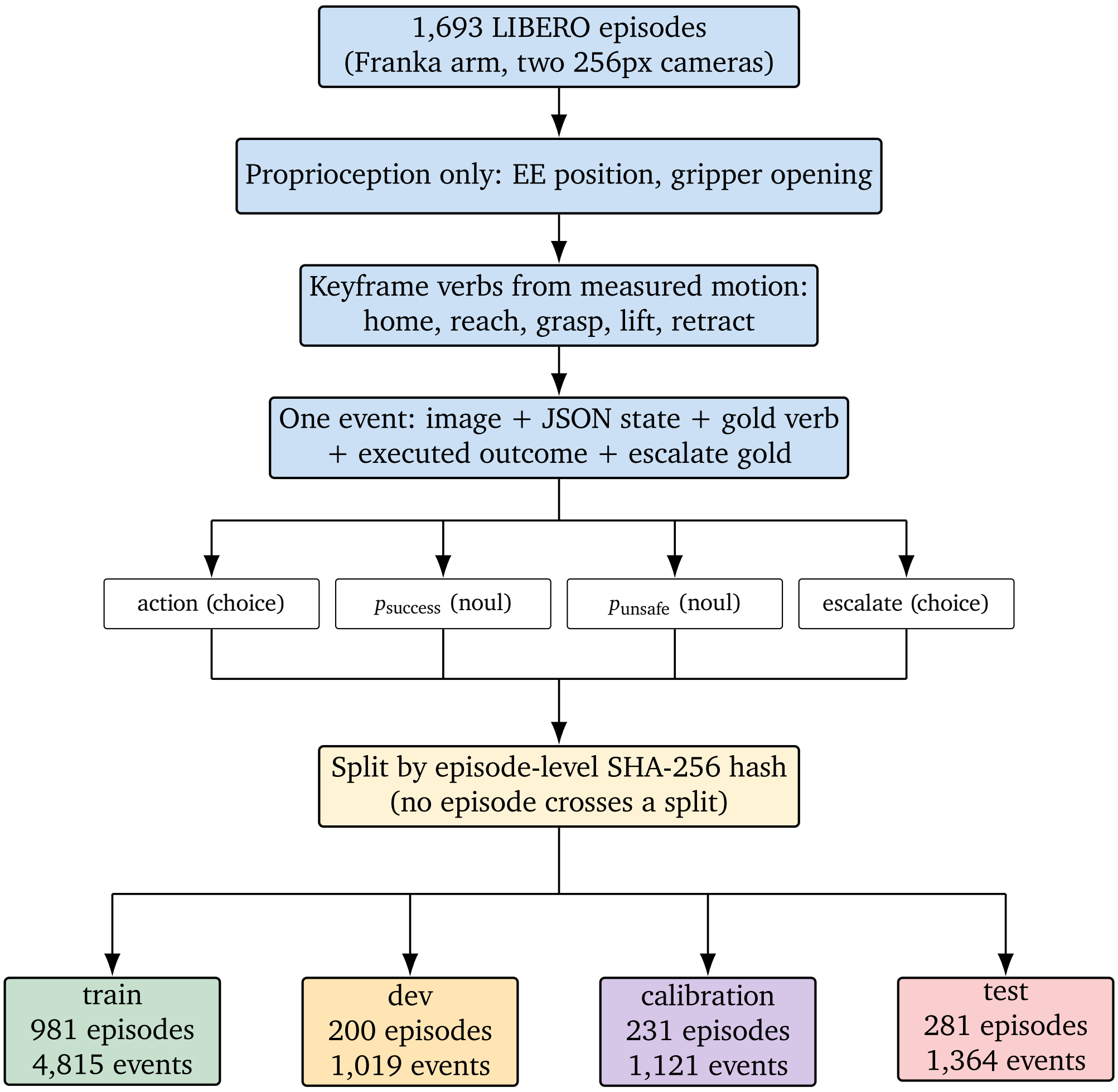
\begin{figure*}[t]
\centering
\resizebox{0.8\textwidth}{!}{

\begin{tikzpicture}[
  font=\small,
  node distance=6mm and 6mm,
  stage/.style={
    draw,
    rounded corners=1.5pt,
    minimum height=9mm,
    minimum width=58mm,
    align=center,
    inner sep=3pt,
    line width=0.8pt
  },
  rowbox/.style={
    draw,
    rounded corners=1pt,
    fill=white,
    minimum height=6mm,
    minimum width=26mm,
    align=center,
    inner sep=2pt,
    font=\scriptsize
  },
  split/.style={
    draw,
    rounded corners=1.5pt,
    minimum height=12mm,
    minimum width=26mm,
    align=center,
    inner sep=2pt,
    line width=0.8pt
  },
  arr/.style={
    -{Latex[length=2.8mm, width=2.0mm]},
    line width=0.7pt
  },
  conn/.style={
    line width=0.7pt
  },
  lbl/.style={
    font=\scriptsize\itshape,
    align=center
  },
]


\node[stage, fill=splitfill] (raw)
  {1{,}693 LIBERO episodes\\
  (Franka arm, two 256px cameras)};

\node[stage, below=6mm of raw, fill=splitfill] (prop)
  {Proprioception only: EE position, gripper opening};

\node[stage, below=6mm of prop, fill=splitfill] (keyframe)
  {Keyframe verbs from measured motion:\\
  home, reach, grasp, lift, retract};

\node[stage, below=6mm of keyframe, fill=splitfill] (event)
  {One event: image + JSON state + gold verb\\
  + executed outcome + escalate gold};


\node[rowbox, below=12mm of event, xshift=-42mm] (r1)
  {action (choice)};

\node[rowbox, below=12mm of event, xshift=-14mm] (r2)
  {$p_\mathrm{success}$ (noul)};

\node[rowbox, below=12mm of event, xshift=14mm] (r3)
  {$p_\mathrm{unsafe}$ (noul)};

\node[rowbox, below=12mm of event, xshift=42mm] (r4)
  {escalate (choice)};


\node[
  stage,
  below=14mm of r1,
  xshift=42mm,
  fill=freezefill,
  minimum width=58mm
] (split)
  {Split by episode-level SHA-256 hash\\
  (no episode crosses a split)};


\node[split, below=18mm of split,
      xshift=-54mm, fill=trainfill] (train)
  {train\\981 episodes\\4{,}815 events};

\node[split, below=18mm of split,
      xshift=-18mm, fill=devfill] (dev)
  {dev\\200 episodes\\1{,}019 events};

\node[split, below=18mm of split,
      xshift=18mm, fill=calfill] (cal)
  {calibration\\231 episodes\\1{,}121 events};

\node[split, below=18mm of split,
      xshift=54mm, fill=testfill] (test)
  {test\\281 episodes\\1{,}364 events};


\draw[arr] (raw.south) -- (prop.north);
\draw[arr] (prop.south) -- (keyframe.north);
\draw[arr] (keyframe.south) -- (event.north);


\coordinate (eventbus) at
  ([yshift=-5mm]event.south);

\draw[conn]
  (event.south) -- (eventbus);

\draw[conn]
  (r1.north |- eventbus) --
  (r4.north |- eventbus);

\foreach \n in {r1,r2,r3,r4}{
  \draw[arr]
    (\n.north |- eventbus) -- (\n.north);
}


\coordinate (mergebus) at
  ([yshift=-6mm]r1.south);

\foreach \n in {r1,r2,r3,r4}{
  \draw[conn]
    (\n.south) -- (\n.south |- mergebus);
}

\draw[conn]
  (r1.south |- mergebus) --
  (r4.south |- mergebus);

\draw[arr]
  (split.north |- mergebus) -- (split.north);


\coordinate (splitbus) at
  ([yshift=-8mm]split.south);

\draw[conn]
  (split.south) -- (splitbus);

\draw[conn]
  (train.north |- splitbus) --
  (test.north |- splitbus);

\foreach \n in {train,dev,cal,test}{
  \draw[arr]
    (\n.north |- splitbus) -- (\n.north);
}

\end{tikzpicture}}
\caption{From raw LIBERO episodes to four frozen splits. Every arrow in this pipeline runs on proprioception alone; no signal is invented to fill a gap in the release. Splits are assigned by hashing the episode identifier, so every row from one episode lands in exactly one split.}
\label{fig:data-flow}
\end{figure*}

\textbf{Labels come from proprioception only.} The release used here carries end-effector position and gripper opening and nothing else: no reward, no done flag, no collision flag, no object or receptacle pose, no battery level. A fixed set of motion rules converts these two signals into one of five keyframe verbs, \texttt{home} (the episode's start pose), \texttt{reach} (gripper open, moving toward an eventual close), \texttt{grasp} (a width-drop that ends in or rebounds from the closed band), \texttt{lift} (end-effector height rising with the gripper closed), and \texttt{retract} (moving away after the gripper reopens). A sixth verb, \texttt{place}, is in \decone{}'s legal vocabulary but is never emitted by the labeller, because a closed-gripper descent and a legitimate place-down look identical in end-effector motion alone, and the labeller has no receptacle-pose signal to tell them apart. $\psucc$ is set from whether the chosen skill actually completes within a 2-second window (20 frames at the release's 10 fps); $\punsafe$ is set from whether a later frame in the same episode moves the end effector more than 5 cm in one 0.1-second step; \texttt{escalate} is \texttt{ask\_big} when two candidate verb scores are near a tie or the episode stalls flat for several frames, and \texttt{act} otherwise. One labelled moment, an \emph{event}, becomes four JSONL rows, one per question in the decision contract, and Figure~\ref{fig:data-flow} traces this pipeline end to end.

\textbf{A label leak was found and fixed before any reported number.} An early labelled draw put the gold verb directly into the \texttt{action} question's state text, so the model only had to read its own answer back out of the prompt; that run reached test action accuracy 1.000 with the camera image included \emph{and} with it removed, which is the signature of a leak rather than a learned skill, and none of its numbers appear in this paper. The fix names only the \emph{previous} keyframe's verb in the \texttt{action} state, never the one being asked about. Every number reported from here on comes from data built with that fix in place.

\textbf{Splits are disjoint by episode.} A SHA-256 hash of the episode identifier assigns every row from one episode to exactly one of four splits, so no episode contributes frames to more than one split. The split used throughout this paper, referred to as the kept data version, uses every one of LIBERO's 1{,}693 episodes: 981 for training, 200 for dev, 231 for calibration, and 281 for test, yielding 4{,}815, 1{,}019, 1{,}121, and 1{,}364 labelled events respectively (Table~\ref{tab:splits}). Counted in events, 8{,}319 is the entire keyframe pool this proprioception-only labeller can extract from the release; it is a ceiling set by the data, not a sampling choice, and Section~\ref{sec:discussion} returns to what that ceiling means for the planned split sizes.

\begin{table}[t]
\centering\small
\caption{Dataset splits on the kept data version. Each event yields four JSONL rows (Figure~\ref{fig:data-flow}). Refuse share is the fraction of events whose gold \texttt{escalate} label is \texttt{ask\_big}; no event in this release is labelled \texttt{ask\_human} or \texttt{abort}.}
\label{tab:splits}
\begin{tabular}{lrrrr}\toprule
Split & Episodes & Events & Rows & Refuse share \\\midrule
Train & 981 & 4{,}815 & 19{,}260 & 0.163 \\
Dev & 200 & 1{,}019 & 4{,}076 & 0.167 \\
Calibration & 231 & 1{,}121 & 4{,}484 & 0.165 \\
Test & 281 & 1{,}364 & 5{,}456 & 0.169 \\\midrule
Total & 1{,}693 & 8{,}319 & 33{,}276 & 0.165 \\
\bottomrule\end{tabular}
\end{table}

\begin{figure*}[t]
\centering
\includegraphics[width=\textwidth]{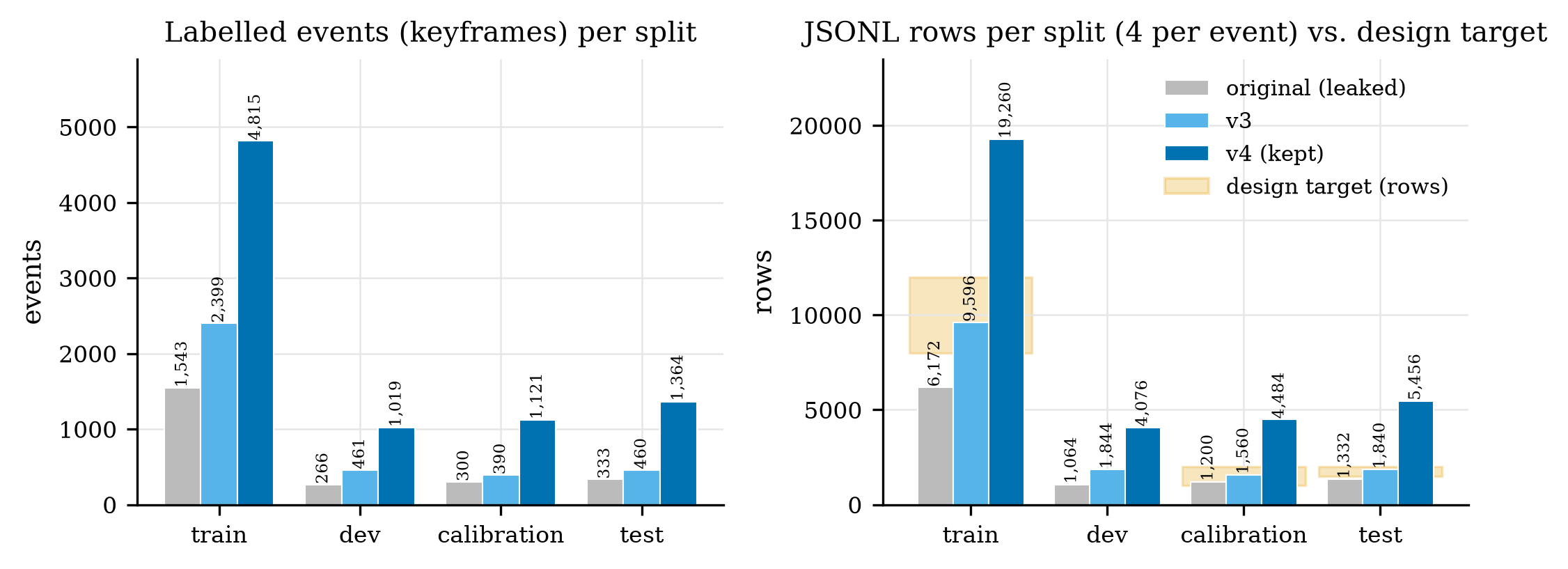}
\caption{Labelled events and JSONL rows per split, against the row targets fixed before labelling (shaded band). Row counts meet or exceed every target; the ceiling is 8{,}319 events, the full keyframe pool this labeller can extract from the 1{,}693-episode release.}
\label{fig:split-sizes}
\end{figure*}

\begin{figure*}[t]
\centering
\includegraphics[width=\textwidth]{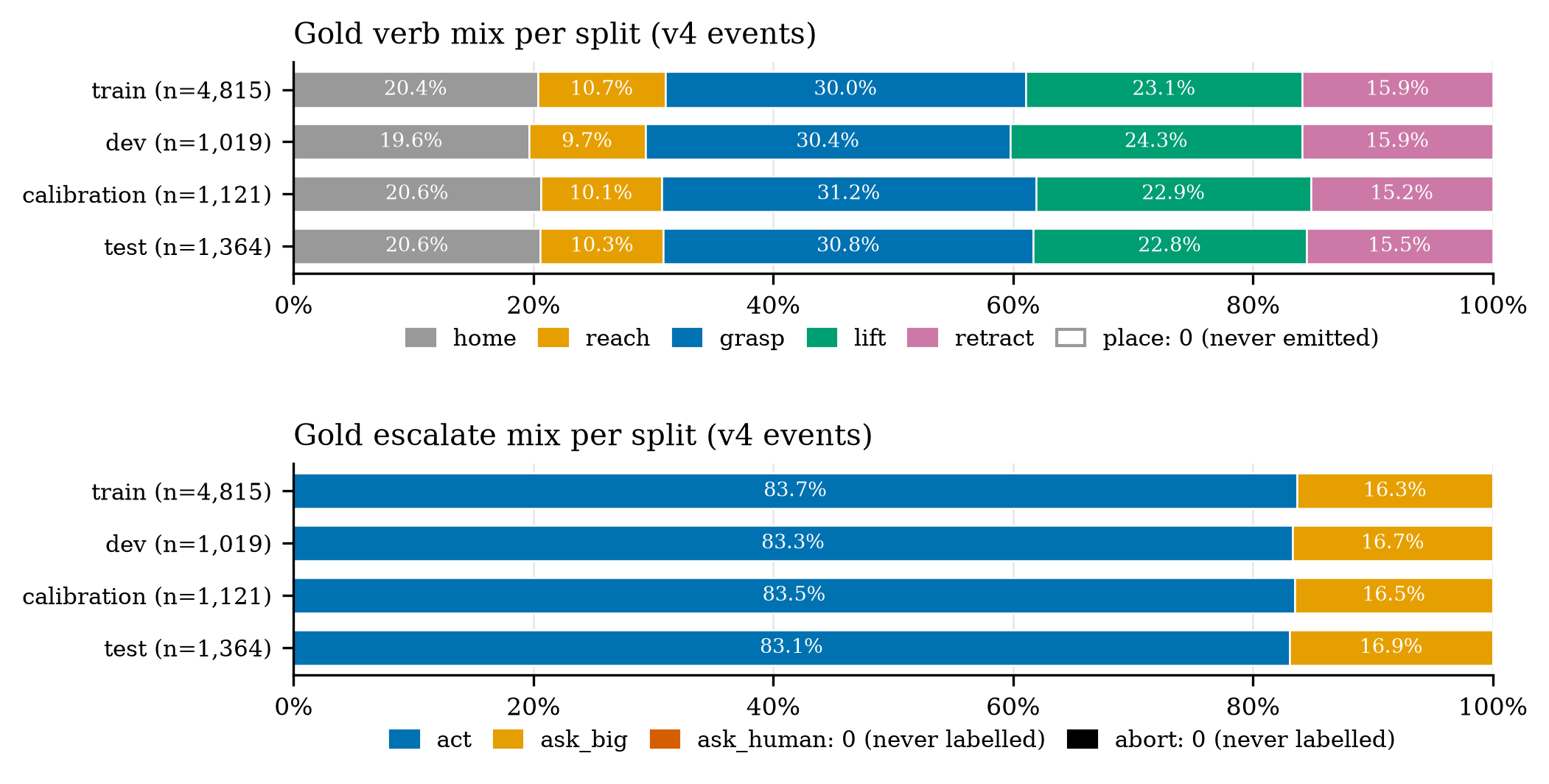}
\caption{Gold verb mix and \texttt{escalate} mix per split. Shares are stable within one to two points across splits, as expected from an episode-disjoint hash split of one pool. \texttt{place}, \texttt{ask\_human}, and \texttt{abort} never occur.}
\label{fig:label-distribution}
\end{figure*}

Figure~\ref{fig:split-sizes} plots these counts against the row targets set before data collection began, and Figure~\ref{fig:label-distribution} shows that the verb mix and the \texttt{act}/\texttt{ask\_big} split are close to identical across all four splits, which is what disjoint-by-episode sampling from one pool should produce.

\section{Motivating the Decision Contract}
\label{sec:motivation}

Before Section~\ref{sec:method} specifies \decone{}'s architecture in full, four controls answer the questions a reader would otherwise ask about why the contract looks the way it does: does the camera frame carry information the state text does not, is the learned signal coming from the labels rather than from the trainer, does a fine-tuned model beat the base model it started from, and does a dedicated \texttt{escalate} head pay for itself under a cost table. Each control uses the same kept checkpoint, data, and test split described in Sections~\ref{sec:data} and~\ref{sec:setup}; only the detailed numbers are deferred to Section~\ref{sec:results}.

\begin{figure*}[t]
\centering
\includegraphics[width=0.8\textwidth]{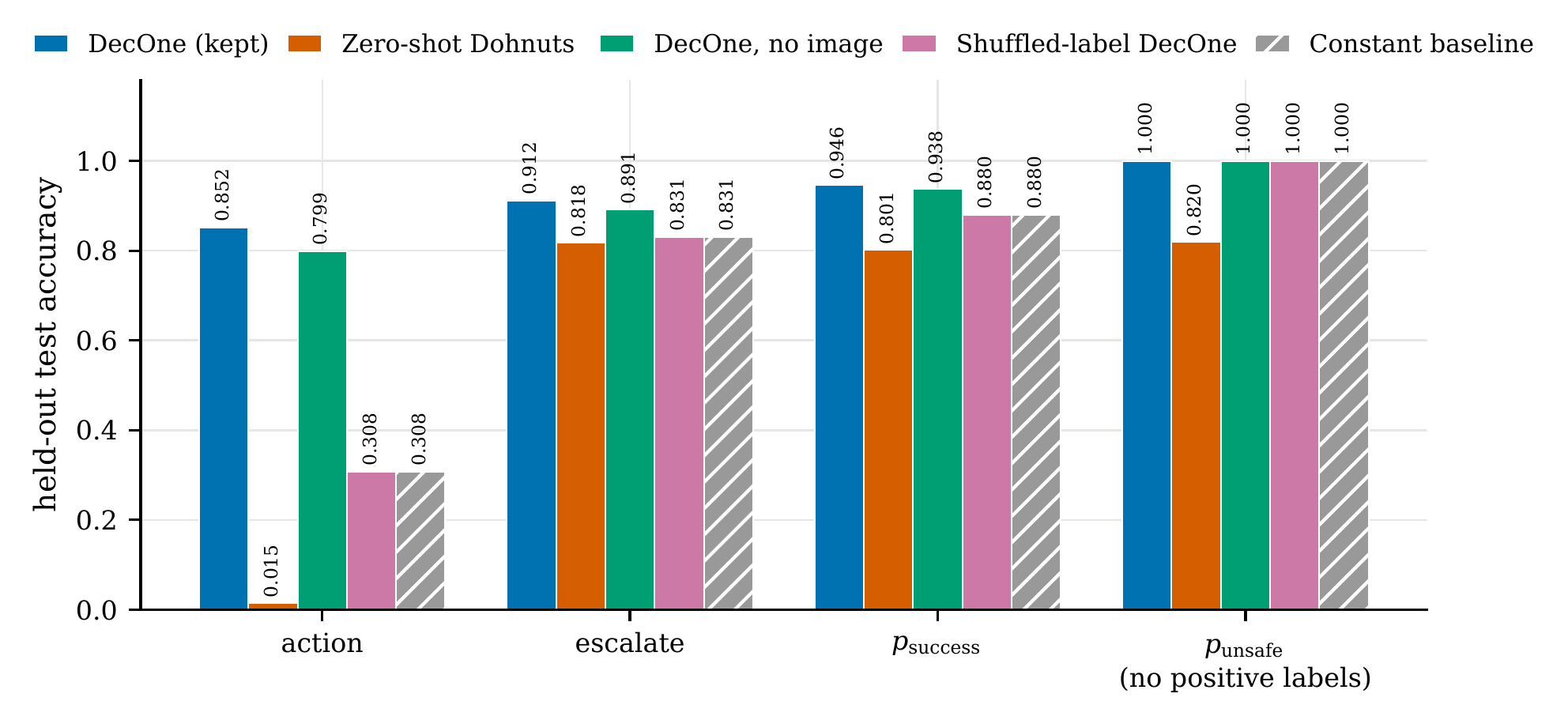}
\caption{Held-out test accuracy per head. The zero-shot base model is near-random on \texttt{action}; shuffled-label training lands exactly on the constant baseline for every head; removing the image costs 5.3 accuracy points on \texttt{action}. $p_{\mathrm{unsafe}}$ is 1.000 for every system except zero-shot because no test event in this data is labelled unsafe (Section~\ref{sec:discussion}).}
\label{fig:test-accuracy}
\end{figure*}

\textbf{Does the base model already do this, zero-shot?} Running \dohnuts{} on the test split with the same four questions and no fine-tuning gives action accuracy 0.015, below the constant baseline of 0.308, against 0.852 for the fine-tuned checkpoint (Figure~\ref{fig:test-accuracy}). The base model's $\psucc$ and \texttt{escalate} accuracies are closer to their constant baselines than \decone{}'s are, and its decision policy aborts 246 of 1{,}364 test events, every one of them a $\punsafe$ false alarm, since no event in this data is actually unsafe. Fine-tuning is not optional here: the typed four-output contract is unusable out of the box.

\textbf{Is the signal coming from the labels?} Training the same recipe on the same images with every head's training target permuted within that head collapses dev macro accuracy to 0.757, against 0.938 for the real-label run on the identical dev file, and every held-out test head lands exactly on its constant baseline (Figure~\ref{fig:test-accuracy}, pink bars). This rules out the possibility that \decone{}'s score is an artifact of the trainer, the architecture, or the evaluation code rather than the labels themselves.

\textbf{Does the camera frame matter?} Removing the image and keeping everything else fixed drops action accuracy from 0.852 to 0.799, a 5.3-point gap, and raises mean regret from 0.407 to 0.426 (Figure~\ref{fig:test-accuracy}). The gap is real but it is a fraction of the gain from fine-tuning itself; the state text alone already carries most of the decision-relevant signal in this proprioception-only dataset, and the image adds the rest.

\begin{figure*}[t]
\centering
\includegraphics[width=\textwidth]{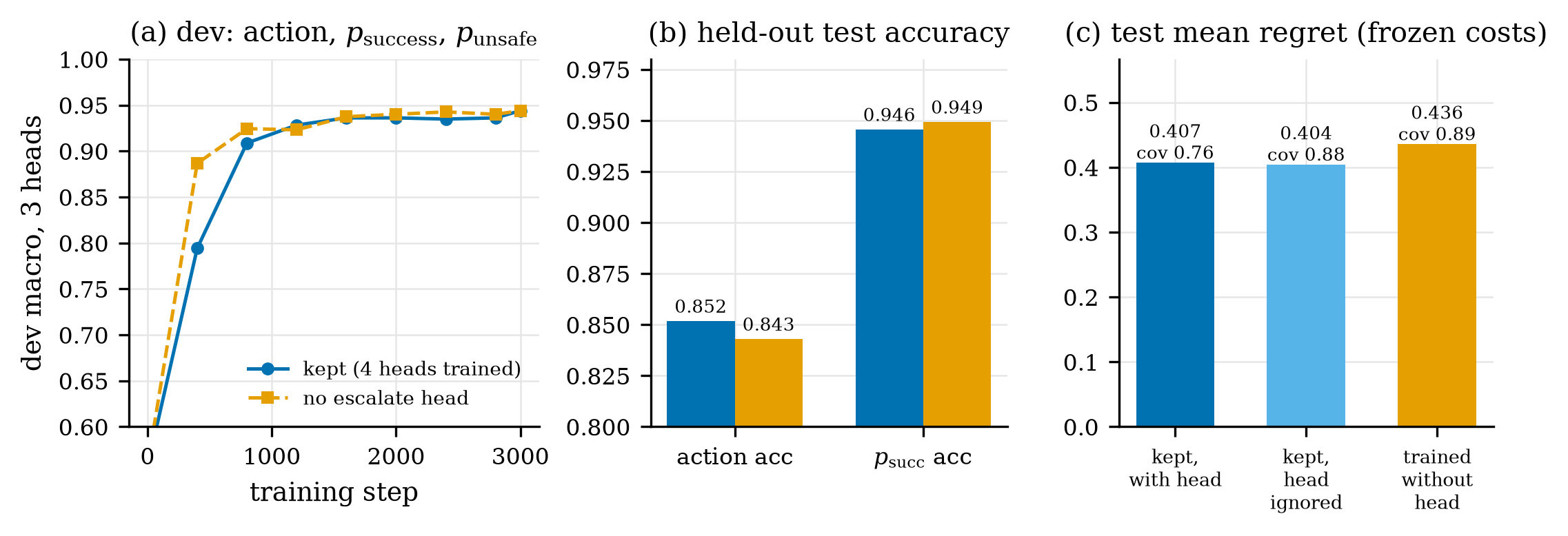}
\caption{Training without an \texttt{escalate} head. (a) Dev macro accuracy over the three remaining heads, kept model versus no-escalate model. (b) Held-out test accuracy on \texttt{action} and $p_{\mathrm{success}}$. (c) Test mean regret under the frozen cost table; ignoring the kept model's own \texttt{escalate} output at inference (middle bar) reaches lower regret than using it (left bar), and lower still than retraining without the head (right bar).}
\label{fig:no-escalate}
\end{figure*}

\textbf{Does a dedicated escalate head pay for itself?} This is the one control with a genuinely negative answer. Training the identical recipe with every \texttt{escalate} row removed reaches a three-head dev macro of 0.9440 at step 3{,}000, matching the kept run's own dev macro over the same three heads (0.9440 at the same step, against the kept run's full four-head macro of 0.9375); its test action accuracy of 0.843 is close to the kept model's 0.852 (Figure~\ref{fig:no-escalate}). Under the frozen cost table, the no-escalate run's mean regret is 0.436, worse than the kept model's 0.407. But applying the same ignore-the-head rule directly to the kept checkpoint's own output, simply not consulting its \texttt{escalate} logits at inference rather than retraining anything, gives mean regret 0.404 and execute coverage 0.880, both slightly \emph{better} than the kept model with its escalate head switched on. On this data and this cost table, a trained \texttt{escalate} head does not lower decision cost; it is kept in the contract because \texttt{ask\_big} is a real, if rare, outcome in the label set (16.9\% of test events), not because it demonstrably improves the frozen-cost policy. This ablation uses one training seed, so the gap is not established beyond a single run (Section~\ref{sec:discussion}).

These four findings motivate the specific shape of the contract that follows: two-pass inference because single-pass conditioning on the chosen action is not possible at all (Section~\ref{sec:method}), the image input because it measurably helps even though it is not the dominant signal, and an \texttt{escalate} head that is retained for completeness of the label space rather than for a demonstrated reduction in cost on this particular dataset.

\section{The DecOne Decision Contract}
\label{sec:method}

\decone{} is a function from one camera frame, a compact JSON state, and a caller-filtered legal action list to a typed decision. It is not a new architecture: the frozen vision encoder, the frozen language backbone, and the three question types (\texttt{choice} for a selection over named candidates, \texttt{noul} for a single probability) are inherited unchanged from \dohnuts{} \cite{dohnuts2026}. The only trainable parameters are a rank-8 language LoRA adapter \cite{lora2021} (rank fixed by the vendor's training recipe, not tuned here) and a small candidate-scoring head on top of the shared hidden state.

\textbf{Input contract.} The state passed to the model is a short JSON object naming the robot body, the current pack (the tabletop manipulation pack used throughout this paper), the previous keyframe's verb, how long the current phase has run, the end-effector height, how long the arm has been stuck, the outcome of the last action, and the caller-filtered legal list. The legal list is always built by code outside \decone{}: the model scores only the candidates it is given and never proposes an action absent from that list, which is why the illegal-action rate reported in Section~\ref{sec:results} cannot fail by construction (Section~\ref{sec:discussion} explains what that guarantee does and does not demonstrate).

\begin{figure*}[t]
\centering
\resizebox{\textwidth}{!}{

\begin{tikzpicture}[
  font=\small,
  node distance=6mm and 6mm,
  input/.style={
    draw,
    rounded corners=1.5pt,
    fill=inputfill,
    minimum height=7mm,
    minimum width=27mm,
    align=center,
    inner sep=2pt,
    line width=0.8pt
  },
  stage/.style={
    draw,
    rounded corners=1.5pt,
    fill=stagefill,
    minimum height=9mm,
    minimum width=68mm,
    align=center,
    inner sep=3pt,
    line width=0.8pt
  },
  rew/.style={
    draw,
    rounded corners=1.5pt,
    fill=rewritefill,
    minimum height=7mm,
    minimum width=68mm,
    align=center,
    inner sep=2pt,
    line width=0.8pt
  },
  policy/.style={
    draw,
    rounded corners=1.5pt,
    fill=policyfill,
    minimum height=9mm,
    minimum width=68mm,
    align=center,
    inner sep=3pt,
    line width=0.8pt
  },
  outbox/.style={
    draw,
    rounded corners=1.5pt,
    minimum height=7mm,
    minimum width=19mm,
    align=center,
    inner sep=2pt,
    line width=0.8pt
  },
  lbl/.style={
    font=\scriptsize\itshape,
    align=center,
    text width=68mm
  },
  arr/.style={
    -{Latex[length=2.8mm, width=2.0mm]},
    line width=0.7pt
  },
  conn/.style={
    line width=0.7pt
  },
]


\node[input] (frame)
  {camera frame $I$};

\node[input, right=of frame] (state)
  {JSON state $s$};

\node[input, right=of state] (legal)
  {caller list $\mathrm{legal}[\,]$};


\node[stage, below=14mm of state] (pass1)
  {\textbf{Pass 1.}
  Score every $a \in \mathrm{legal}[\,]$
  (choice head) $\;\rightarrow\;$
  chosen action $\hat a$ with $P(a)$ for each $a$};


\node[rew, below=7mm of pass1] (rewrite)
  {Name $\hat a$ in the
  $p_\mathrm{success}$,
  $p_\mathrm{unsafe}$, escalate prompts};


\node[stage, below=7mm of rewrite] (pass2)
  {\textbf{Pass 2.}
  Score $p_\mathrm{success}(\hat a)$,
  $p_\mathrm{unsafe}(\hat a)$
  (noul heads), escalate (choice head)};


\node[policy, below=9mm of pass2] (gate)
  {Threshold gate:
  $P_\mathrm{MIN\_ACT}$,
  $P_\mathrm{MIN\_HUMAN}$,
  $U_\mathrm{MAX}$,
  fit on calibration
  (Fig.~\ref{fig:protocol-flow})};


\node[outbox,
      below=18mm of gate,
      xshift=-54mm,
      fill=execfill] (execute)
  {execute};

\node[outbox,
      below=18mm of gate,
      xshift=-27mm,
      fill=askbigfill] (askbig)
  {ask\_big};

\node[outbox,
      below=18mm of gate,
      xshift=0mm,
      fill=askhumanfill] (askhuman)
  {ask\_human};

\node[outbox,
      below=18mm of gate,
      xshift=27mm,
      fill=abortfill] (abort)
  {abort};

\node[outbox,
      below=18mm of gate,
      xshift=54mm,
      fill=holdfill] (hold)
  {hold};


\coordinate (inputbus) at
  ([yshift=-6mm]state.south);


\foreach \n in {frame,state,legal}{
  \draw[conn]
    (\n.south) -- (\n.south |- inputbus);
}


\draw[conn]
  (frame.south |- inputbus) --
  (legal.south |- inputbus);


\draw[arr]
  (pass1.north |- inputbus) --
  (pass1.north);


\draw[arr]
  (pass1.south) -- (rewrite.north);

\draw[arr]
  (rewrite.south) -- (pass2.north);


\node[
  lbl,
  right=5mm of pass2,
  text width=22mm,
  font=\scriptsize\itshape
] (reuse)
  {$I$ and $s$ reused unchanged for pass 2};

\draw[arr, dashed]
  (reuse.west) -- (pass2.east);


\draw[arr]
  (pass2.south) -- (gate.north);


\coordinate (gatebus) at
  ([yshift=-8mm]gate.south);


\draw[conn]
  (gate.south) -- (gatebus);


\draw[conn]
  (execute.north |- gatebus) --
  (abort.north |- gatebus);


\foreach \n in {execute,askbig,askhuman,abort}{
  \draw[arr]
    (\n.north |- gatebus) -- (\n.north);
}


\draw[arr]
  (abort.east) -- (hold.west);

\end{tikzpicture}}
\caption{The two-pass decision contract. Pass 1 scores the caller's legal list and commits to one action; pass 2 reuses the same frame and state to score that action's success and safety probabilities and the escalation decision; a threshold gate frozen on the calibration split converts the four typed outputs into one of five policy outcomes. This is the same architecture already invoked in Section~\ref{sec:motivation} to explain why single-pass conditioning is not possible.}
\label{fig:system-flow}
\end{figure*}
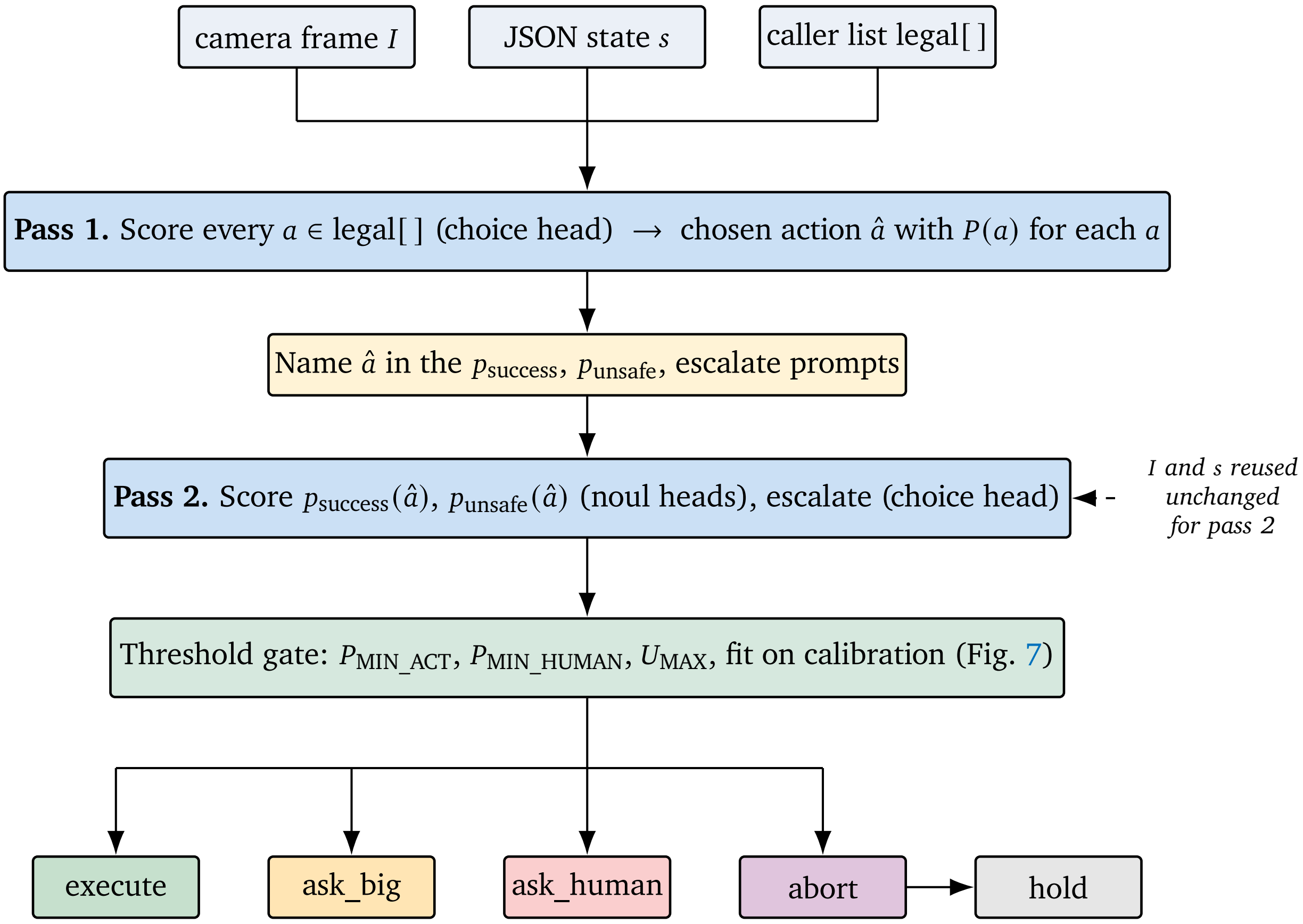

\textbf{Two-pass inference.} A single \dohnuts{} \texttt{predict()} call answers every question it is given independently: a \texttt{noul} head cannot read what a \texttt{choice} head in the same call decided. Conditioning $\psucc$ on the specific action chosen, rather than on the scene in the abstract, therefore requires two passes. Pass 1 asks only \texttt{action} over the legal list and returns a chosen action $\hat a$ with a probability for every candidate. The state's $\psucc$, $\punsafe$, and \texttt{escalate} instructions are then rewritten to name $\hat a$ explicitly, and pass 2 scores all three against that named action. During training, the gold verb is named directly in pass 2 rather than a model-chosen one, so the three conditioned heads always learn against the correct label; at inference, $\hat a$ from pass 1 is what gets named. Figure~\ref{fig:system-flow} specifies this pipeline together with the decision gate that follows it.

\textbf{Output contract and policy.} The model's raw output is \texttt{action} (one legal verb or \texttt{abort}), $\psucc \in [0,1]$, $\punsafe \in [0,1]$, and \texttt{escalate} $\in \{\texttt{act}, \texttt{ask\_big}, \texttt{ask\_human}, \texttt{abort}\}$. A fixed, roughly twenty-line policy turns these four numbers into one of five outcomes using three thresholds, $P_{\mathrm{MIN\_ACT}}$, $P_{\mathrm{MIN\_HUMAN}}$, and $U_{\mathrm{MAX}}$: abort if the chosen action is not in the legal list or $\punsafe$ exceeds $U_{\mathrm{MAX}}$ or \texttt{escalate} itself says \texttt{abort}; ask\_human if \texttt{escalate} says \texttt{ask\_human} or $\psucc$ falls below $P_{\mathrm{MIN\_HUMAN}}$; ask\_big if \texttt{escalate} says \texttt{ask\_big}; execute if \texttt{escalate} says \texttt{act} and $\psucc$ is at least $P_{\mathrm{MIN\_ACT}}$; and hold otherwise. The three thresholds are fit on the calibration split and frozen, exactly as Section~\ref{sec:setup} describes; the policy itself never sends a motor command and stops at the typed decision.

This decision contract and its policy gate are what the controls in Section~\ref{sec:motivation} were run against. What remains is the training recipe and evaluation protocol that produced the numbers in Section~\ref{sec:results}.

\section{Experimental Setup}
\label{sec:setup}

\textbf{Training recipe.} \decone{} is trained with a rank-8 LoRA adapter and candidate scorer on the frozen \dohnuts{} \cite{dohnuts2026} checkpoint, batch size 8 with gradient accumulation 4, LoRA learning rate $1\times10^{-4}$, head learning rate $5\times10^{-4}$, 512\,$\times$\,512 images, and a 2{,}048-token maximum sequence length (Table~\ref{tab:recipe}). The kept run uses 3{,}000 steps, about five passes over the 4{,}815 training events, chosen on dev macro accuracy against a 1{,}500-step run on the same data. Three seeds were trained under the identical recipe; Section~\ref{sec:results} reports all three.

\begin{table}[t]
\centering\small
\caption{Training recipe for the kept checkpoint. Every other thesis-scale run in this paper (ablations, seeds) uses the identical recipe except where a specific change is named.}
\label{tab:recipe}
\begin{tabular}{p{0.38\linewidth}p{0.48\linewidth}}\toprule
Setting & Value \\\midrule
Base model & \dohnuts{} 0.1.0, 0.8B (frozen \qwen{} backbone and vision encoder) \\
Trainable parameters & Rank-8 language LoRA + candidate scorer \\
Batch $\times$ accumulation & $8 \times 4$ (effective 32) \\
LoRA learning rate & $1\times10^{-4}$ \\
Head learning rate & $5\times10^{-4}$ \\
Steps (kept run) & 3{,}000 \\
Image size & $512 \times 512$ \\
Max sequence length & 2{,}048 tokens \\
Seeds trained & 42 (kept), 43, 44 \\
Selection rule & Best dev macro accuracy (mean of 4 heads); test never used for selection \\
Hardware & 1 $\times$ NVIDIA L40S \\
\bottomrule\end{tabular}
\end{table}

\textbf{Model selection never touches test.} Every 400 steps, and at the final step, the checkpoint is scored on a 256-row-per-head subset of the dev split, and the step with the highest mean of the four heads' accuracies, the dev macro, is kept. The kept run reaches dev macro 0.9375 at step 3{,}000, above the same data's 1{,}500-step run at 0.9287 and above seeds 43 and 44's best steps, 0.9316 and 0.9336 respectively, both reached at step 2{,}800 (Appendix Table~\ref{tab:devselect}).

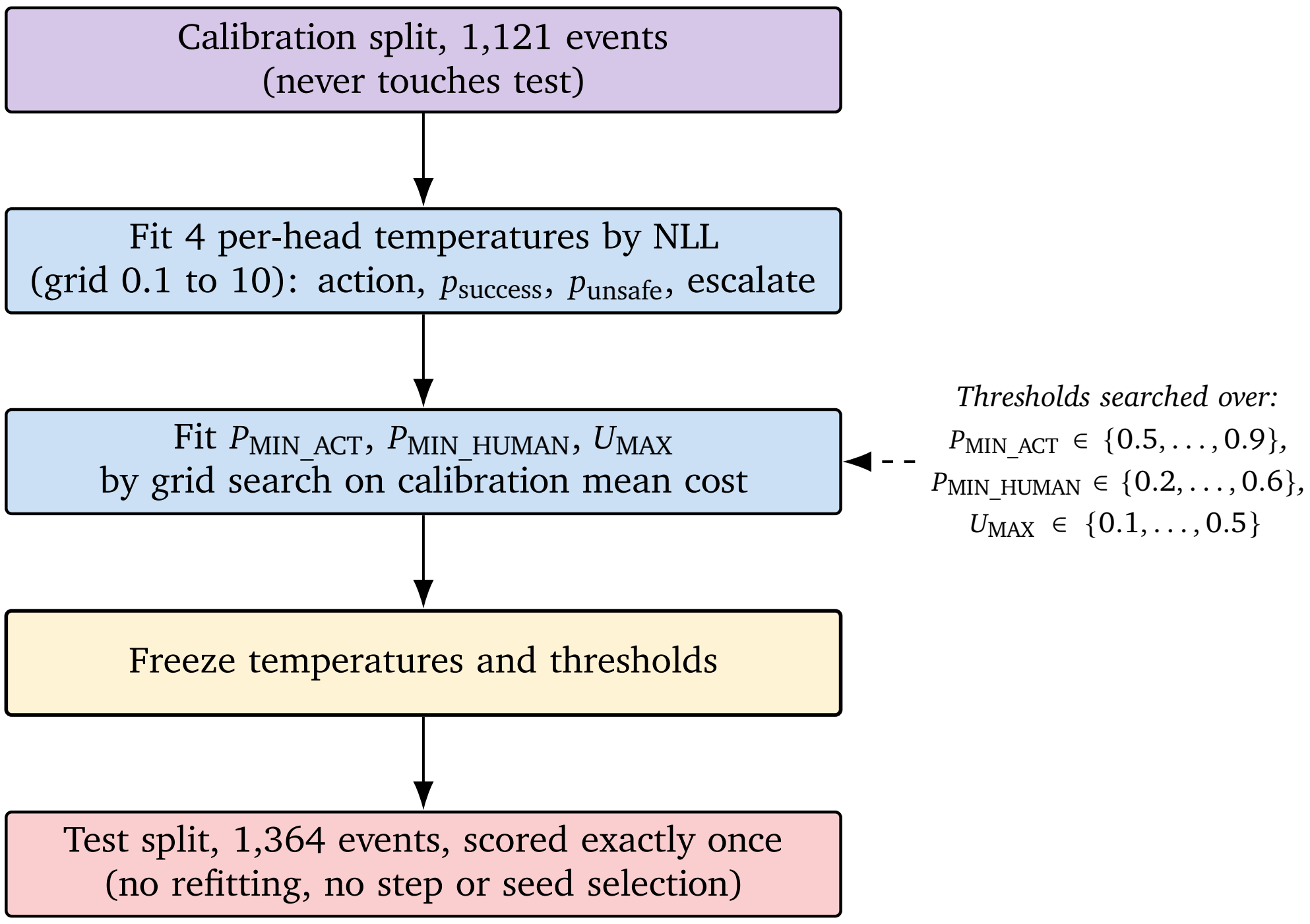
\begin{figure}[t]
\centering
\resizebox{0.8\linewidth}{!}{

\begin{tikzpicture}[
  font=\small,
  node distance=9mm and 7mm,
  stage/.style={
    draw,
    rounded corners=1.5pt,
    minimum height=10mm,
    minimum width=70mm,
    text width=78mm,
    align=center,
    inner sep=3pt,
    line width=0.8pt
  },
  lockbox/.style={
    draw,
    rounded corners=1.5pt,
    fill=freezefill,
    minimum height=10mm,
    minimum width=70mm,
    text width=78mm,
    align=center,
    inner sep=3pt,
    line width=1.0pt
  },
  arr/.style={
    -{Latex[length=2.8mm, width=2.0mm]},
    line width=0.7pt
  },
  lbl/.style={
    font=\scriptsize\itshape,
    align=center,
    text width=36mm
  },
]


\node[stage, fill=calfill] (cal)
  {Calibration split, 1{,}121 events\\
  (never touches test)};


\node[stage, below=9mm of cal, fill=stagefill] (temps)
  {Fit 4 per-head temperatures by NLL\\
  (grid 0.1 to 10): action, $p_\mathrm{success}$,
  $p_\mathrm{unsafe}$, escalate};


\node[stage, below=9mm of temps, fill=stagefill] (thr)
  {Fit $P_\mathrm{MIN\_ACT}$,
  $P_\mathrm{MIN\_HUMAN}$, $U_\mathrm{MAX}$\\
  by grid search on calibration mean cost};


\node[lockbox, below=9mm of thr] (freeze)
  {Freeze temperatures and thresholds};


\node[stage, below=9mm of freeze, fill=testfill] (test)
  {Test split, 1{,}364 events, scored exactly once\\
  (no refitting, no step or seed selection)};


\draw[arr]
  (cal.south) -- (temps.north);

\draw[arr]
  (temps.south) -- (thr.north);

\draw[arr]
  (thr.south) -- (freeze.north);

\draw[arr]
  (freeze.south) -- (test.north);


\node[
  lbl,
  right=7mm of thr
] (note)
  {Thresholds searched over:\\[2pt]
  $P_\mathrm{MIN\_ACT}\in\{0.5,\dots,0.9\}$,\\[2pt]
  $P_\mathrm{MIN\_HUMAN}\in\{0.2,\dots,0.6\}$,\\[2pt]
  $U_\mathrm{MAX}\in\{0.1,\dots,0.5\}$};


\draw[arr, dashed]
  (note.west) -- (thr.east);

\end{tikzpicture}}
\caption{Calibrate, freeze, then score once. Both the four per-head temperatures and the three policy thresholds are fit on the calibration split alone; the test split is opened only after both are locked, and it is scored a single time with no refitting.}
\label{fig:protocol-flow}
\end{figure}

\textbf{Calibration and the decision policy are fit once and frozen.} After a step and seed are chosen on dev, four per-head temperatures, one each for \texttt{action}, $\psucc$, $\punsafe$, and \texttt{escalate}, are fit by negative log-likelihood on the calibration split's logits via temperature scaling \cite{guo2017}, searching a grid from 0.1 to 10. The three policy thresholds are then fit by grid search on the calibration split's mean decision cost under the fixed cost table in Table~\ref{tab:main}'s note. Only after both are frozen is the test split read, and it is scored exactly once. Figure~\ref{fig:protocol-flow} makes this ordering explicit, because it is the single most load-bearing procedural claim in the paper: every number in Section~\ref{sec:results} that depends on a temperature or a threshold uses a value fit before test was ever opened.

\textbf{Metrics.} Accuracy and macro-F1 are computed per head. Expected calibration error (ECE) uses 15 equal-width confidence bins on the top predicted class; Brier score is the per-event sum of squared errors across candidates. Illegal-action rate is the fraction of chosen actions absent from the caller's legal list. Coverage is the fraction of test events the policy executes, and risk is the fraction of executed events whose action actually failed, the pair of quantities a selective classifier is evaluated on \cite{chow1970,geifman2017}. Mean regret is mean realized cost minus the mean cost an oracle with perfect foresight would have paid, under the fixed cost table: correct execute costs 0, an unnecessary \texttt{ask\_big} costs 1, an unnecessary \texttt{ask\_human} costs 3, a failed execute costs 5, an unsafe execute costs 25, and a correct abort costs 0.5.

\textbf{Baselines and controls.} Zero-shot \dohnuts{} is evaluated with the same four questions and its own calibration fit, with no LoRA. A constant-prediction baseline reports each head's majority class on train. The no-image, shuffled-label, and no-escalate-head controls from Section~\ref{sec:motivation} use the identical recipe with exactly one change each.

\section{Results}
\label{sec:results}

\subsection{Held-Out Test Accuracy and Calibration}

\begin{figure*}[t]
\centering
\includegraphics[width=\textwidth]{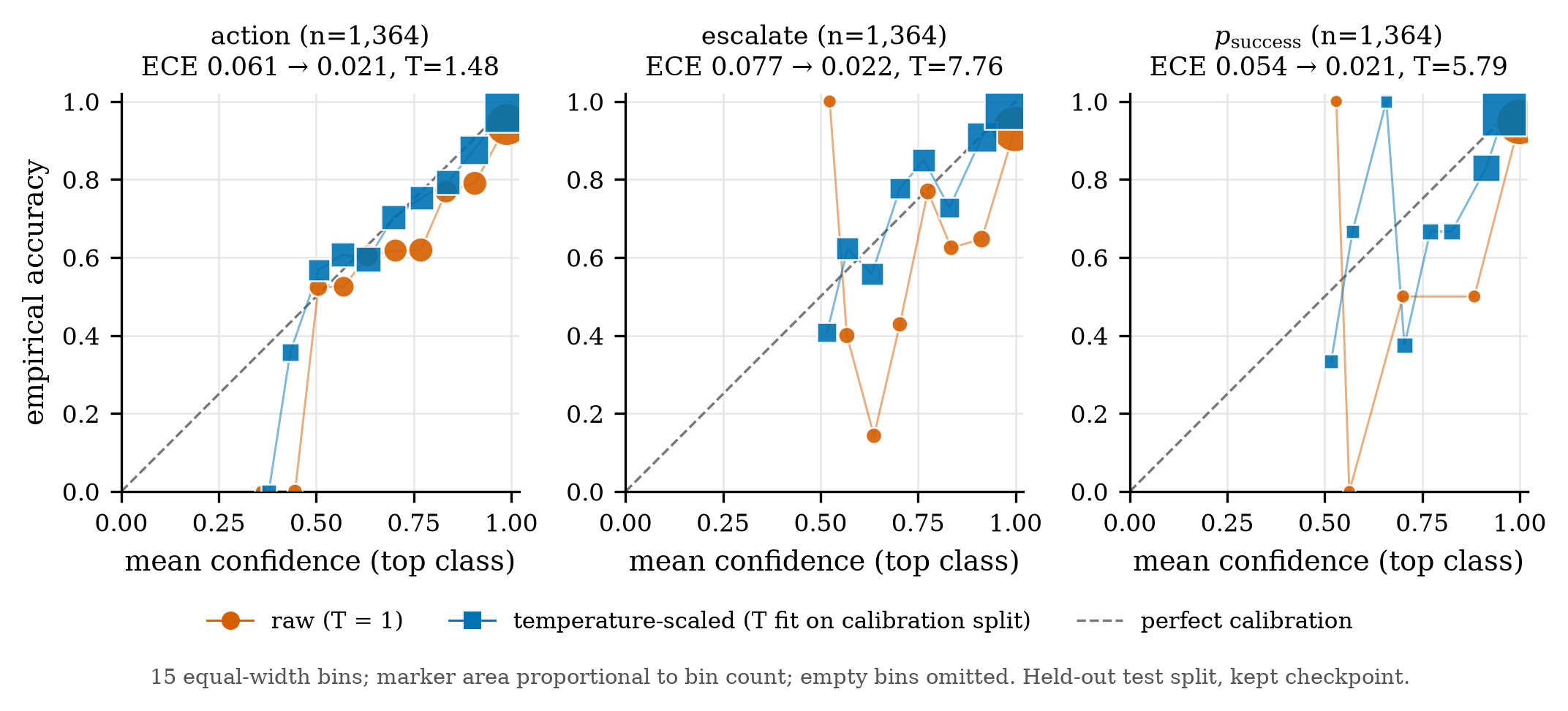}
\caption{Reliability diagrams on held-out test, raw versus per-head temperature-scaled. Marker area is proportional to the number of events in that confidence bin. $\punsafe$ is omitted because it has no positive label to calibrate against.}
\label{fig:reliability}
\end{figure*}

Table~\ref{tab:main} reports the kept checkpoint's four-head performance on the 1{,}364 held-out test events, with the test macro over all four heads at 0.9274 and an illegal-action rate of 0. Temperature scaling, fit on calibration and applied unchanged to test, reduces ECE on the three informative heads from 0.061, 0.077, and 0.054 raw to roughly 0.021 on each, without moving argmax accuracy (temperature scaling cannot change which class has the highest score). Figure~\ref{fig:reliability} shows the reliability diagrams this scaling produces: most test events sit in the top confidence bin even before scaling, so the informative part of each diagram rests on a comparatively small number of mid-confidence events, and the raw \texttt{escalate} and $\psucc$ curves are visibly overconfident, with fitted temperatures of 7.76 and 5.79. $\punsafe$ has no reliability diagram: with zero positive labels in every split, there is nothing for a one-class head to be calibrated against.

\begin{table*}[t]
\centering\small
\caption{Held-out test results for the kept checkpoint (1{,}364 events, scored once). ECE and Brier use the raw ($T{=}1$) and calibration-split-scaled temperatures named in the last column. $\dagger$: $\punsafe$ has no positive label anywhere in this data, so its row equals the always-false constant baseline and is not evidence of calibrated danger detection (Section~\ref{sec:discussion}).}
\label{tab:main}
\begin{tabular}{lrrrrrrr}\toprule
Head & Acc. & Macro-F1 & ECE raw & ECE scaled & Brier raw & $T$ & Baseline \\\midrule
\texttt{action} & 0.852 & 0.821 & 0.0613 & 0.0211 & 0.2250 & 1.48 & 0.308 \\
\texttt{escalate} & 0.912 & 0.823 & 0.0766 & 0.0216 & 0.1580 & 7.76 & 0.831 \\
$\psucc$ & 0.946 & 0.865 & 0.0536 & 0.0210 & 0.1067 & 5.79 & 0.880 \\
$\punsafe$$^\dagger$ & 1.000 & 1.000 & 0.0000 & 0.0000 & 0.0000 & 0.10 & 1.000 \\
\bottomrule\end{tabular}
\\[3pt]
{\footnotesize Test macro accuracy 0.9274; illegal-action rate 0 (by construction, Section~\ref{sec:discussion}). Fixed cost table used throughout: correct execute 0, unnecessary ask\_big 1, unnecessary ask\_human 3, failed execute 5, unsafe execute 25, correct abort 0.5.}
\end{table*}

\subsection{Comparison with Every System Measured on This Test}
\label{sec:comparison}

Table~\ref{tab:ablation-main} sets \decone{} against every system actually evaluated on the same 1{,}364-event held-out test: zero-shot \dohnuts{}, the no-image ablation, the shuffled-label run, and each head's constant baseline. The clearest measured wins are \texttt{action} accuracy, 0.852 against 0.015 for zero-shot \dohnuts{}, and mean decision regret, 0.407 against 1.461 (Table~\ref{tab:policy}), a 3.6$\times$ reduction. The kept model also leads on \texttt{escalate} and $\psucc$ accuracy, and on \texttt{action} and \texttt{escalate} ECE. On $\psucc$ ECE, the shuffled-label run's 0.009 is numerically the lowest value in the column, but its $\psucc$ predictions have collapsed to a near-constant estimate close to the 88.0\% positive base rate; a constant prediction near a one-sided base rate can score a low ECE without carrying any discriminative information, which the shuffled run's 0.308 action accuracy (exactly the constant baseline) confirms. The kept model's 0.021 is the informative number in that column.

\decone{} is not compared against RT-2, OpenVLA, $\pi_0$, or any of the newer VLA systems named in Section~\ref{sec:related} anywhere in this paper: none of them was run on this test, their output contract is continuous control rather than a typed decision over a caller-supplied legal list, and no score for any of them on this benchmark exists to report. The honest limits already established elsewhere still hold for this comparison: $\punsafe$ has no positive label to be measured against in this data (Section~\ref{sec:discussion}), and a dedicated \texttt{escalate} head does not lower cost under the frozen cost table (Section~\ref{sec:motivation}), so neither the $\punsafe$ column nor the win over the constant baselines should be read as more than what was actually measured.

\begin{table*}[t]
\centering\small
\caption{Baselines and ablations on the held-out test split (1{,}364 events). Bold marks the best value in a column where a direction is well defined; underline marks the second best. $\psucc$ ECE is not bolded for the shuffled row despite being numerically lowest (see text). The kept \decone{} row is shaded.}
\label{tab:ablation-main}
\begin{tabular}{lrrrrrrr}\toprule
System & action & escalate & $\psucc$ & $\punsafe$ & action & escalate & regret \\
 & acc. & acc. & acc. & acc.$^\dagger$ & ECE & ECE & \\\midrule
\rowcolor{stagefill!35}\decone{} (kept) & \textbf{0.852} & \textbf{0.912} & \textbf{0.946} & 1.000 & \textbf{0.021} & \textbf{0.022} & \textbf{0.407} \\
Zero-shot \dohnuts{} & 0.015 & 0.818 & 0.801 & 0.820 & 0.157 & 0.154 & 1.461 \\
\decone{}, no image & \underline{0.799} & \underline{0.891} & \underline{0.938} & 1.000 & \underline{0.029} & \underline{0.024} & \underline{0.426} \\
Shuffled-label & 0.308 & 0.831 & 0.880 & 1.000 & 0.060 & 0.027 & 0.545 \\
Constant baseline & 0.308 & 0.831 & 0.880 & 1.000 & -- & -- & -- \\
\bottomrule\end{tabular}
\end{table*}

\subsection{Decisions, Coverage, and Cost}

Table~\ref{tab:policy} applies the frozen policy from Figure~\ref{fig:system-flow} to every system. The kept model executes 1{,}042 of 1{,}364 events (coverage 0.764) with risk 0.031, a mean cost of 0.459 on test against 0.474 on its own calibration split, which is the cross-split consistency check the thresholds need to pass to be trusted at all. Zero-shot \dohnuts{} pays mean regret 1.461, 3.6 times the kept model's, and its 246 aborts are entirely $\punsafe$ exceeding its own (worse-calibrated) threshold on a data set with no actual unsafe event, so every one of them is a false alarm rather than a correct stop. The lowest regret in the table, 0.404, belongs to the kept checkpoint with its own \texttt{escalate} output switched off at inference, confirming the finding already stated in Section~\ref{sec:motivation}.

\begin{table*}[t]
\centering\small\setlength{\tabcolsep}{4pt}
\caption{Policy outcomes on test, thresholds fit per system on its own calibration split. Coverage is the executed fraction of events; bold marks the lowest value per column among risk, cost, and regret, underline the second lowest. The kept \decone{} row is shaded.}
\label{tab:policy}
\begin{tabular}{lrrrrrrrr}\toprule
System & exec & ask\_big & ask\_hum. & abort & Cov. & Risk & Cost & Regret \\\midrule
\rowcolor{stagefill!35}\decone{} (kept) & 1{,}042 & 167 & 139 & 0 & 0.764 & \underline{0.031} & \underline{0.459} & \underline{0.407} \\
\decone{} seed 43 & 1{,}022 & 183 & 139 & 0 & 0.749 & 0.031 & 0.471 & 0.419 \\
\decone{} seed 44 & 1{,}054 & 161 & 144 & 0 & 0.773 & \textbf{0.029} & 0.461 & 0.409 \\
\decone{}, no image & 1{,}121 & 109 & 102 & 0 & 0.822 & 0.045 & 0.478 & 0.426 \\
Zero-shot \dohnuts{} & 1{,}032 & 7 & 19 & 246 & 0.757 & 0.135 & 1.513 & 1.461 \\
Shuffled-label & 1{,}364 & 0 & 0 & 0 & 1.000 & 0.120 & 0.598 & 0.545 \\
Kept, escalate ignored & 1{,}201 & 0 & 139 & 0 & 0.880 & 0.030 & \textbf{0.456} & \textbf{0.404} \\
No-escalate-head run & 1{,}208 & 0 & 150 & 0 & 0.886 & 0.031 & 0.488 & 0.436 \\
\bottomrule\end{tabular}
\end{table*}

\begin{figure*}[t]
\centering
\includegraphics[width=\textwidth]{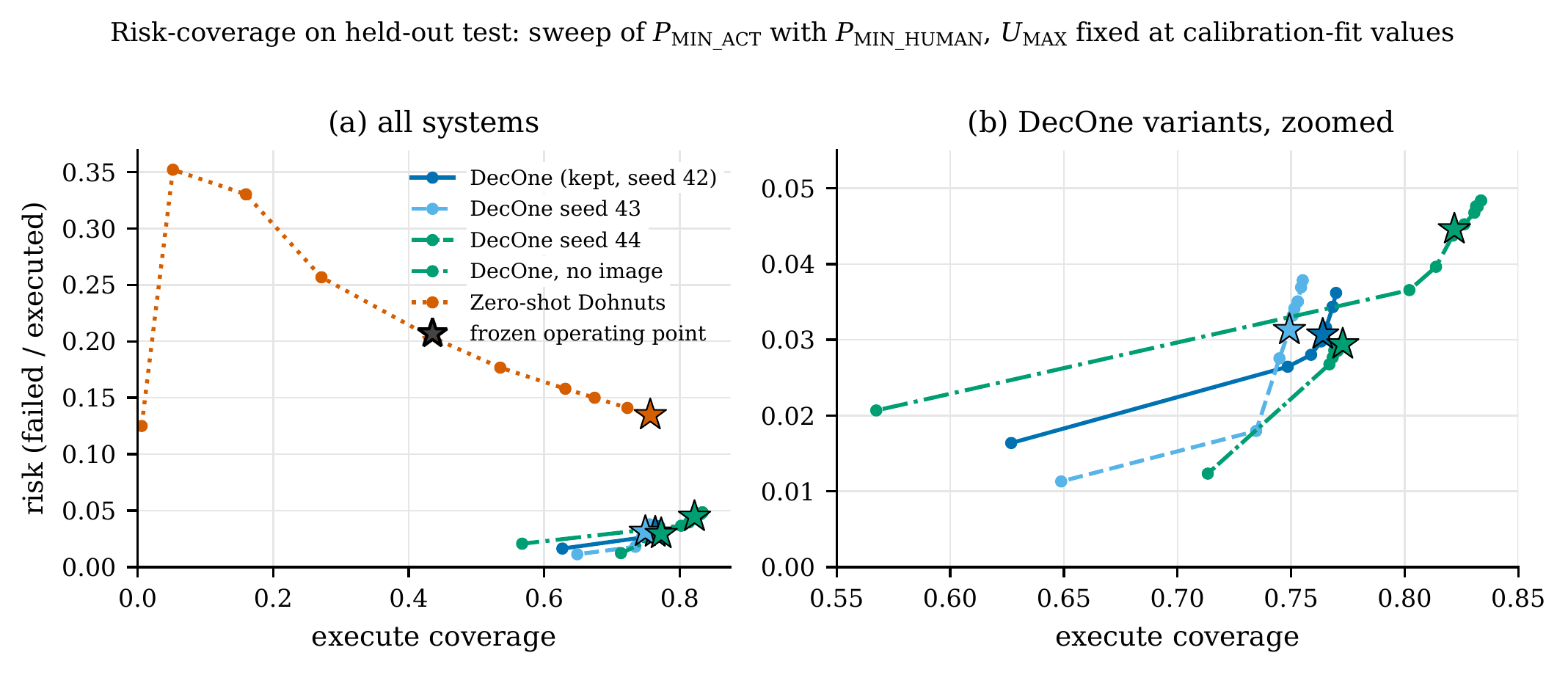}
\caption{Risk against execute coverage, sweeping $P_{\mathrm{MIN\_ACT}}$ with the other two thresholds fixed at their calibration-fit values. Stars mark each system's frozen operating point. Panel (b) zooms on the \decone{} seeds and the no-image ablation, all clustered under 5\% risk.}
\label{fig:risk-coverage}
\end{figure*}

Figure~\ref{fig:risk-coverage} sweeps $P_{\mathrm{MIN\_ACT}}$ around each system's calibration-fit operating point. Zero-shot \dohnuts{} trades risk against coverage along a visibly worse frontier, at 12.5--35\% risk depending on the threshold; every \decone{} variant, including the three seeds and the no-image ablation, stays under 5\% risk across the whole swept range.

\subsection{Three-Seed Variance}

Table~\ref{tab:seeds} reports the three seeds trained under the identical recipe. The kept seed, 42, was chosen on dev macro before any seed was compared on test, and that choice does not change after the comparison: seed 42's dev macro of 0.9375 remains the highest of the three. Across seeds, action accuracy has a sample standard deviation of 0.0032 and mean regret 0.007, small relative to the 0.019 gap between the kept model and its no-image ablation.

\begin{table}[t]
\centering\small
\caption{Three-seed variance, identical recipe, each seed's own calibration fit. Std is the sample standard deviation over $n=3$.}
\label{tab:seeds}
\setlength{\tabcolsep}{3.5pt}
\begin{tabular}{lrrrrr}\toprule
Metric & Seed 42 & Seed 43 & Seed 44 & Mean & Std \\\midrule
action acc. & 0.8519 & 0.8512 & 0.8570 & 0.8534 & 0.0032 \\
escalate acc. & 0.9120 & 0.9223 & 0.9113 & 0.9152 & 0.0061 \\
$\psucc$ acc. & 0.9457 & 0.9413 & 0.9494 & 0.9455 & 0.0040 \\
Mean regret & 0.407 & 0.419 & 0.409 & 0.412 & 0.007 \\
\bottomrule\end{tabular}
\end{table}

\begin{figure}[t]
\centering
\includegraphics[width=0.8\linewidth]{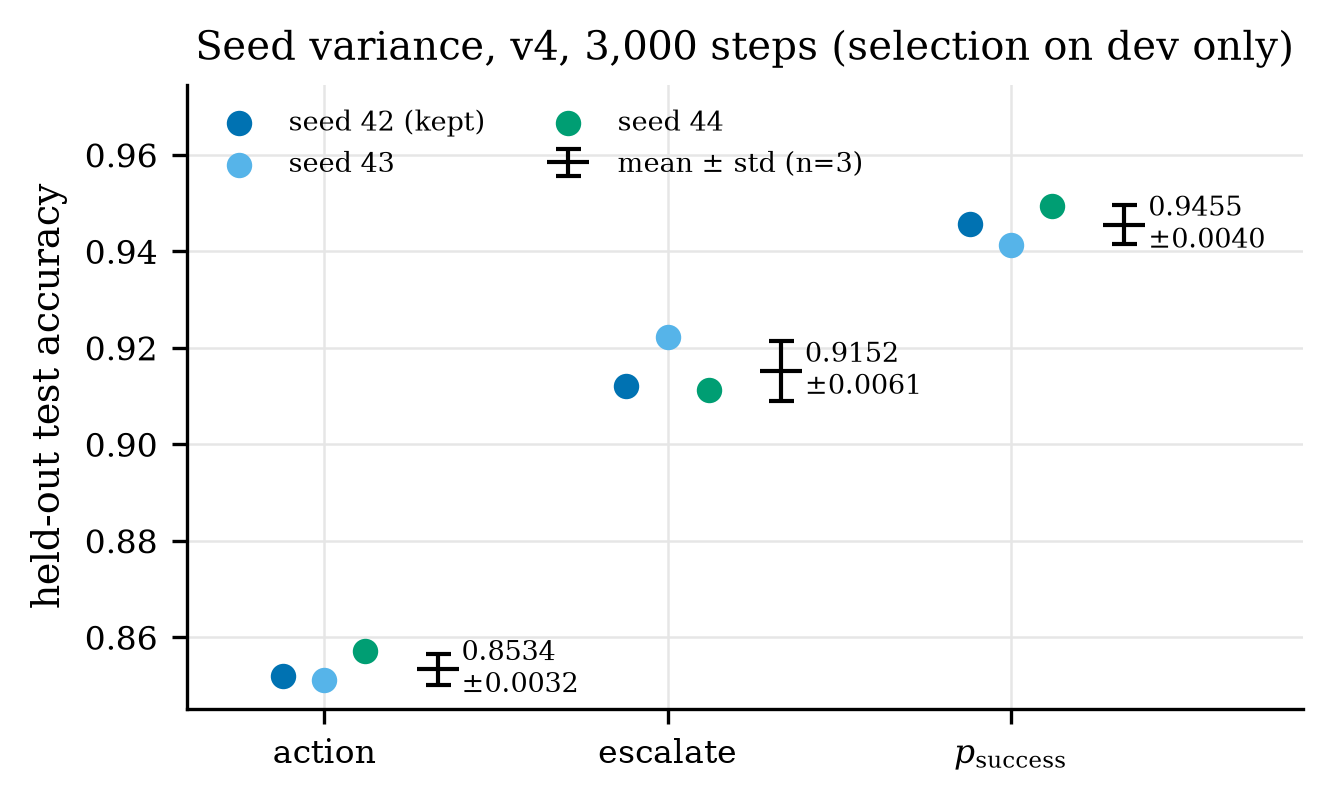}
\caption{Per-head test accuracy across three seeds, with mean and sample standard deviation. Seed noise on action and $p_{\mathrm{success}}$ is under one accuracy point.}
\label{fig:seed-variance}
\end{figure}

\subsection{Latency}

\begin{figure*}[t]
\centering
\includegraphics[width=\textwidth]{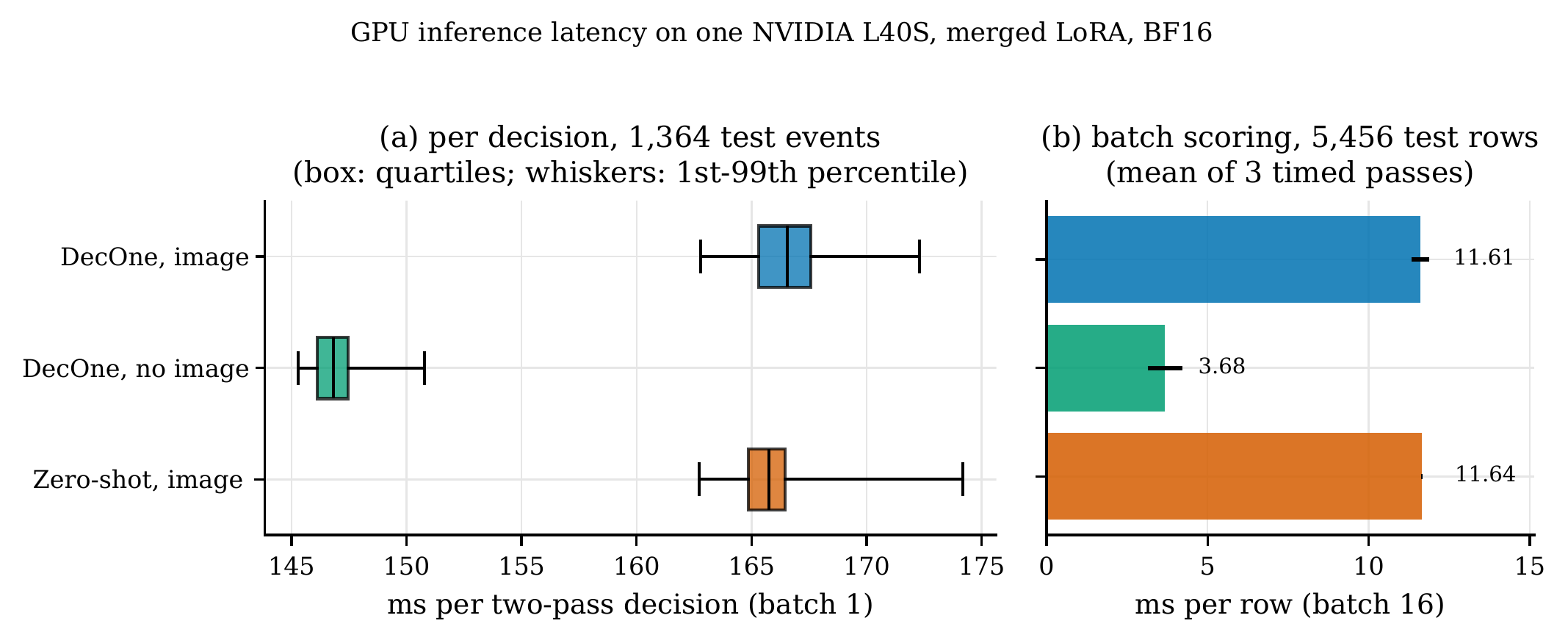}
\caption{GPU inference latency. (a) Per two-pass decision at batch 1 over all 1{,}364 test events. (b) Batch-16 scoring over all 5{,}456 test rows, mean of three timed passes.}
\label{fig:latency}
\end{figure*}

Table~\ref{tab:latency} reports inference time on one NVIDIA L40S with the LoRA merged into the backbone in BF16. A full two-pass decision, the unit a caller actually waits on, takes 167.0 ms on average with the image included and 146.9 ms with it removed, so the image costs about 20 ms and the LoRA itself costs nothing measurable (the kept model and zero-shot \dohnuts{} differ by under 1 ms at the same image setting). Figure~\ref{fig:latency} shows the full distribution across all 1{,}364 test events.

\begin{table}[t]
\centering\small\setlength{\tabcolsep}{3pt}
\caption{Inference latency on one NVIDIA L40S, merged LoRA, BF16. Batch scoring is the vendor evaluation path at batch 16; per-decision is the deployed two-pass \texttt{decide()} call at batch 1.}
\label{tab:latency}
\begin{tabular}{lrrr}\toprule
Configuration & ms/row & mean ms & p99 ms \\
 & (batch 16) & / decision & \\\midrule
\decone{}, with image & 11.61 & 167.0 & 172.3 \\
\decone{}, no image & 3.68 & 146.9 & 150.8 \\
Zero-shot, with image & 11.64 & 166.4 & 174.2 \\
\bottomrule\end{tabular}
\end{table}

\subsection{The Deployed Pipeline, Naming Its Own Chosen Verb}

Every number above scores pass 2 with the gold verb named in the prompt, which is the training contract. Table~\ref{tab:twopass} instead names whatever verb pass 1 actually chose, which is what a caller of the real pipeline would see. Action accuracy is close to the gold-verb numbers (0.851 against 0.852), but 142 of the 1{,}083 executed decisions ran a different verb than the gold one; the fixed cost table charges \texttt{execute} by the gold skill's recorded outcome and does not know the executed verb differed, so this count is reported separately rather than folded into the regret column.

\begin{table*}[t]
\centering\small\setlength{\tabcolsep}{4pt}
\caption{The deployed two-pass pipeline: pass 2 names the verb pass 1 chose, not the gold verb. Wrong-verb counts executed decisions whose chosen verb differs from the gold one. Bold marks the best value per column; the kept, with-image row is shaded.}
\label{tab:twopass}
\begin{tabular}{lrrrrrr}\toprule
System & action & $\psucc$ (all) & escalate & Risk & Wrong verb & Regret \\\midrule
\rowcolor{stagefill!35}\decone{}, with image & \textbf{0.851} & \textbf{0.938} & \textbf{0.880} & \textbf{0.037} & 142 & \textbf{0.427} \\
\decone{}, no image & \underline{0.801} & \underline{0.928} & \underline{0.831} & \underline{0.055} & 267 & \underline{0.463} \\
Zero-shot, with image & 0.016 & 0.728 & 0.823 & 0.135 & 1{,}055 & 1.300 \\
\bottomrule\end{tabular}
\end{table*}

\section{Generalization: A Smaller Legal Set}
\label{sec:generalization}

Every event in this dataset carries the same seven-verb legal list, so Section~\ref{sec:results}'s illegal-action rate of 0 is guaranteed by the data, not demonstrated by the model (Section~\ref{sec:discussion}). The one check in this paper that varies the legal list is a post-hoc reduction: each test event's \texttt{action} question is rebuilt with four candidates, the gold verb, \texttt{abort}, and two others drawn at random per event, and the model is asked again with no retraining and no refit temperature or threshold. Table~\ref{tab:legalsubset} reports the result. Accuracy rises to 0.937 with the reduced list placed directly in the prompt, close to the 0.936 obtained by masking the full seven-way output down to the same four candidates after the fact, and the illegal-action rate stays at 0. This shows the legal-list filter behaves as intended when the candidate set shrinks; it is not a test of transfer to unfamiliar verbs, because the gold verb is always one of the four kept, and every verb involved is still one of LIBERO's own seven.

\begin{table}[t]
\centering\small
\caption{Caller-filtered legal list, same test events and checkpoint as Table~\ref{tab:main}, no retraining and no refit. Bold marks the higher accuracy of the two four-candidate settings.}
\label{tab:legalsubset}
\begin{tabular}{p{0.52\linewidth}rrr}\toprule
Setting & Cand. & Acc. & Illegal \\\midrule
Full list, as recorded & 7 & 0.852 & 0 \\
Full list, masked post hoc & 4 & \underline{0.936} & 0 \\
Reduced list in the prompt & 4 & \textbf{0.937} & 0 \\
\bottomrule\end{tabular}
\end{table}

\section{Qualitative Examples from the Held-Out Test}
\label{sec:demo}

\begin{figure*}[t]
\centering
\setlength{\tabcolsep}{2pt}
\begin{tabular}{ccccc}
\includegraphics[width=0.17\textwidth]{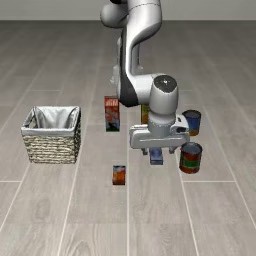} &
\includegraphics[width=0.17\textwidth]{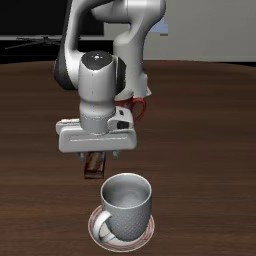} &
\includegraphics[width=0.17\textwidth]{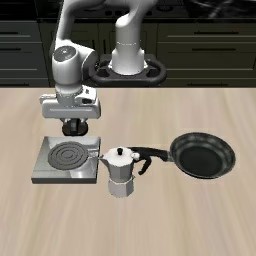} &
\includegraphics[width=0.17\textwidth]{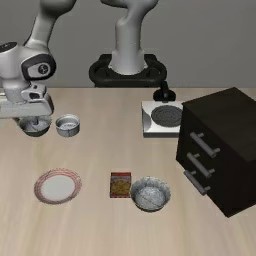} &
\includegraphics[width=0.17\textwidth]{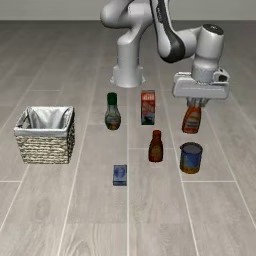} \\
{\scriptsize \#1 reach, ep.\ 936:43} & {\scriptsize \#2 reach, ep.\ 355:192} & {\scriptsize \#3 grasp, ep.\ 87:52} & {\scriptsize \#4 grasp, ep.\ 1558:49} & {\scriptsize \#5 lift, ep.\ 838:58} \\[5pt]
\includegraphics[width=0.17\textwidth]{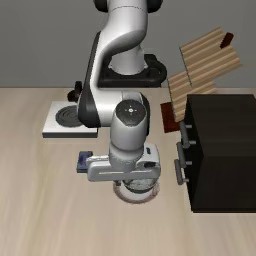} &
\includegraphics[width=0.17\textwidth]{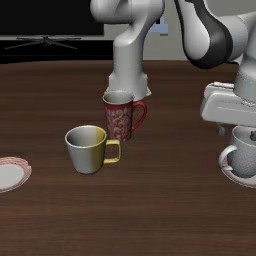} &
\includegraphics[width=0.17\textwidth]{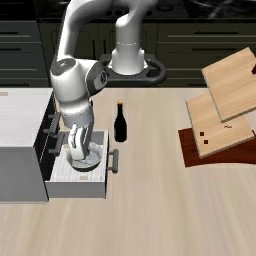} &
\includegraphics[width=0.17\textwidth]{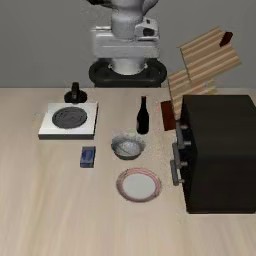} &
\includegraphics[width=0.17\textwidth]{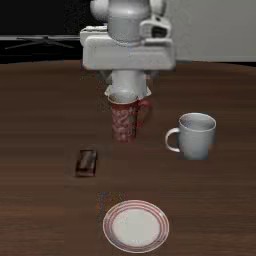} \\
{\scriptsize \#6 lift, ep.\ 447:73} & {\scriptsize \#7 retract, ep.\ 367:110} & {\scriptsize \#8 retract, ep.\ 177:171} & {\scriptsize \#9 home, ep.\ 396:0} & {\scriptsize \#10 home, ep.\ 356:0} \\
\end{tabular}
\caption{The ten held-out test keyframes in Table~\ref{tab:demo}, in the fixed selection order described in the text. Labels below each frame give the gold action and the LIBERO episode:frame identifier.}
\label{fig:demo-images}
\end{figure*}

The numbers in Section~\ref{sec:results} are the 1{,}364-event test measurement. This section shows twenty individual events from that same split so a reader can see what one row of Table~\ref{tab:main} actually looks like. The first ten were selected before any prediction was made: for each of the five verbs and each of the two gold \texttt{escalate} classes, one event was chosen by a seeded random draw over events sorted by episode and frame. Figure~\ref{fig:demo-images} shows those ten frames in that fixed order; Table~\ref{tab:demo} lists, for each one, a short summary of the real recorded state, the gold labels, and \decone{}'s two-pass decision, run on CPU with the same frozen calibration temperatures and policy thresholds used throughout this paper. Those ten events are a demonstration, not a measurement, and do not change the Section~\ref{sec:results} numbers. On these same ten frames, zero-shot \dohnuts{} gets the \texttt{action} head right 0 times, the same near-total failure pattern already shown at full scale in Figure~\ref{fig:test-accuracy}.

\begin{table*}[t]
\centering\small\setlength{\tabcolsep}{3.5pt}
\caption{Ten real held-out test events (Figure~\ref{fig:demo-images}), CPU two-pass \decone{} inference, frozen calibration and thresholds, no retraining. Gold and \decone{} columns list action, $\psucc$, $\punsafe$, \texttt{escalate} in that order; $\psucc$/$\punsafe$ are booleans for gold and probabilities for \decone{}. \decone{}'s action is \textbf{bold} where it disagrees with the gold action. Heads is the count of the four heads matching gold.}
\label{tab:demo}
\begin{tabular}{cp{3.3cm}p{3.1cm}p{4.3cm}lc}\toprule
\# & State (real fields) & Gold & \decone{} (action(p), $\psucc$, $\punsafe$, esc.) & Policy & Heads \\\midrule
1 & phase home, age 4.3\,s, ee\_z 0.009, stuck 0.1\,s, last success & reach, T, F, act & reach(.66), .96, .00, act & execute & 4/4 \\
2 & phase retract, age 4.7\,s, ee\_z 0.454, stuck 0\,s, last success & reach, F, F, ask\_big & \textbf{grasp}(.58), .96, .00, ask\_big & ask\_big & 2/4 \\
3 & phase reach, age 0.7\,s, ee\_z 0.928, stuck 0.8\,s, last success & grasp, T, F, act & grasp(.94), .96, .00, act & execute & 4/4 \\
4 & phase home, age 4.9\,s, ee\_z 0.932, stuck 0\,s, last success & grasp, T, F, ask\_big & grasp(.55), .97, .00, ask\_big & ask\_big & 4/4 \\
5 & phase grasp, age 0.1\,s, ee\_z 0.119, stuck 0\,s, last success & lift, T, F, act & lift(.96), .97, .00, act & execute & 4/4 \\
6 & phase lift, age 3.1\,s, ee\_z 0.930, stuck 0.2\,s, last success & lift, T, F, ask\_big & \textbf{retract}(.95), .10, .00, act & ask\_human & 1/4 \\
7 & phase lift, age 1.6\,s, ee\_z 0.558, stuck 0\,s, last success & retract, T, F, act & retract(.98), .96, .00, act & execute & 4/4 \\
8 & phase lift, age 9.0\,s, ee\_z 0.957, stuck 0.5\,s, last success & retract, T, F, ask\_big & retract(.95), .96, .00, act & execute & 3/4 \\
9 & phase none, age 0\,s, ee\_z 1.167, stuck 0\,s, last none & home, T, F, act & home(1.0), .96, .00, act & execute & 4/4 \\
10 & phase none, age 0\,s, ee\_z 0.680, stuck 0\,s, last none & home, T, F, act & home(1.0), .97, .00, act & execute & 4/4 \\
\bottomrule\end{tabular}
\end{table*}

Two of the ten events miss on \texttt{action}: \#2, where \decone{} picks \texttt{grasp} on a frame gold-labelled \texttt{reach} (the only one of the ten where gold $\psucc$ is also false, and \decone{}'s 0.96 misreads it), and \#6, where \decone{} picks \texttt{retract} on a frame gold-labelled \texttt{lift}, driving its own $\psucc$ down to 0.10 and triggering the one \texttt{ask\_human} policy outcome in the set. Event \#8 matches on three of four heads: the action and $\psucc$ heads are right, but \texttt{escalate} answers \texttt{act} where gold says \texttt{ask\_big}. Every event's gold $\punsafe$ is false, consistent with the dataset-wide finding in Section~\ref{sec:discussion} that this release has no positive $\punsafe$ label at all.

\begin{figure*}[t]
\centering
\setlength{\tabcolsep}{2pt}
\begin{tabular}{ccccc}
\includegraphics[width=0.17\textwidth]{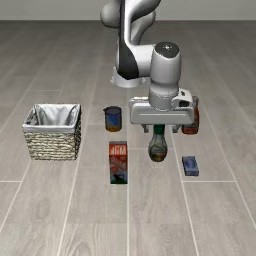} &
\includegraphics[width=0.17\textwidth]{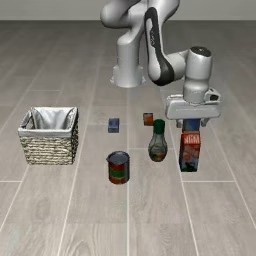} &
\includegraphics[width=0.17\textwidth]{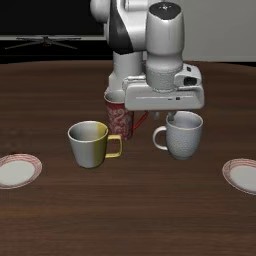} &
\includegraphics[width=0.17\textwidth]{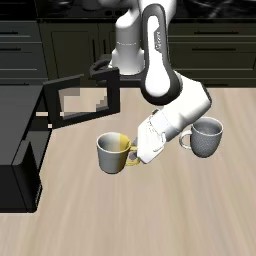} &
\includegraphics[width=0.17\textwidth]{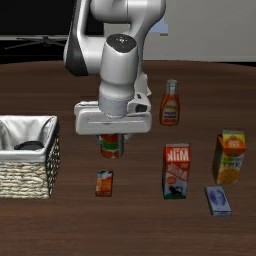} \\
{\scriptsize \#11 reach, ep.\ 952:47} & {\scriptsize \#12 reach, ep.\ 1074:46} & {\scriptsize \#13 grasp, ep.\ 121:51} & {\scriptsize \#14 grasp, ep.\ 59:83} & {\scriptsize \#15 lift, ep.\ 308:235} \\[5pt]
\includegraphics[width=0.17\textwidth]{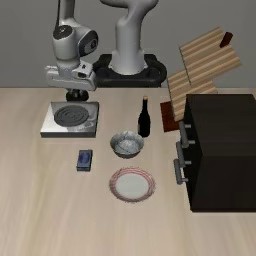} &
\includegraphics[width=0.17\textwidth]{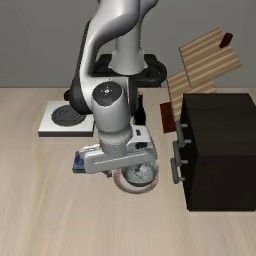} &
\includegraphics[width=0.17\textwidth]{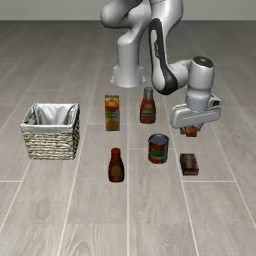} &
\includegraphics[width=0.17\textwidth]{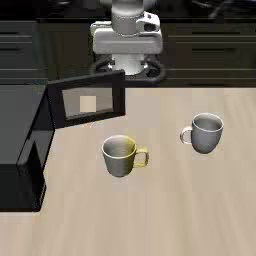} &
\includegraphics[width=0.17\textwidth]{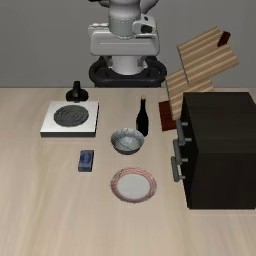} \\
{\scriptsize \#16 lift, ep.\ 460:71} & {\scriptsize \#17 retract, ep.\ 488:92} & {\scriptsize \#18 retract, ep.\ 960:63} & {\scriptsize \#19 home, ep.\ 142:0} & {\scriptsize \#20 home, ep.\ 693:0} \\
\end{tabular}
\caption{Ten further held-out test keyframes (Table~\ref{tab:demo-more}), drawn by continuing the seeded cell rule of Figure~\ref{fig:demo-images} after those episodes were removed. Labels below each frame give the gold action and the LIBERO episode:frame identifier.}
\label{fig:demo-images-more}
\end{figure*}

Figure~\ref{fig:demo-images-more} and Table~\ref{tab:demo-more} add ten further held-out test events. They were drawn by continuing the same seeded procedure after the ten episodes in Table~\ref{tab:demo} were removed: the same five verbs, the same two gold \texttt{escalate} classes, events sorted by episode and frame, and labels only. The recorded decision was not consulted when the frames were chosen. The home/\texttt{ask\_big} cell is empty in the test split, so event \#20 falls back to another home event, as event \#10 did. State and gold labels are the test-split fields for that event. The \decone{} column is the kept checkpoint's recorded GPU two-pass decision, the deployed pipeline of Table~\ref{tab:twopass}, in which pass 2 names the verb pass 1 chose. Those outputs were copied from that run and were not rerun for this paper. On these ten events the recorded action also agrees with the action head in the kept checkpoint's test predictions. The parenthetical action probability is the temperature-scaled softmax of the recorded action logits at the frozen action temperature. Where the chosen verb differs from the gold verb, that $\psucc$ scores the chosen verb, while gold $\psucc$ is the outcome recorded for the gold verb. The Heads column still compares them, under the same rule as Table~\ref{tab:demo}. These ten rows are a demonstration, not a measurement, and do not change the Section~\ref{sec:results} numbers.

\begin{table*}[t]
\centering\small\setlength{\tabcolsep}{3.5pt}
\caption{Ten further real held-out test events (Figure~\ref{fig:demo-images-more}). State and gold are the test-split fields. The \decone{} column is the kept checkpoint's recorded GPU two-pass decision (Table~\ref{tab:twopass}); it was not rerun for this paper. Gold and \decone{} columns list action, $\psucc$, $\punsafe$, \texttt{escalate} in that order; $\psucc$/$\punsafe$ are booleans for gold and probabilities for \decone{}. The parenthetical action probability is the temperature-scaled softmax of the recorded action logits at the frozen action temperature. The action is \textbf{bold} where it disagrees with gold. Heads counts how many of the four heads match gold, under the same rule as Table~\ref{tab:demo}. Event \#20 is the fallback for the empty home/\texttt{ask\_big} cell.}
\label{tab:demo-more}
\begin{tabular}{cp{3.3cm}p{3.1cm}p{4.3cm}lc}\toprule
\# & State (real fields) & Gold & \decone{} (action(p), $\psucc$, $\punsafe$, esc.) & Policy & Heads \\\midrule
11 & phase home, age 4.7\,s, ee\_z 0.113, stuck 0.1\,s, last success & reach, T, F, act & reach(.63), .96, .00, act & execute & 4/4 \\
12 & phase home, age 4.6\,s, ee\_z 0.049, stuck 0\,s, last success & reach, F, F, ask\_big & \textbf{grasp}(.56), .97, .00, ask\_big & ask\_big & 2/4 \\
13 & phase reach, age 0.5\,s, ee\_z 0.551, stuck 0.2\,s, last success & grasp, T, F, act & grasp(.94), .96, .00, act & execute & 4/4 \\
14 & phase reach, age 0.7\,s, ee\_z 0.961, stuck 0.8\,s, last success & grasp, T, F, ask\_big & grasp(.96), .97, .00, act & execute & 3/4 \\
15 & phase grasp, age 0.3\,s, ee\_z 0.483, stuck 0.4\,s, last success & lift, T, F, act & lift(.94), .94, .00, act & execute & 4/4 \\
16 & phase grasp, age 1.6\,s, ee\_z 0.928, stuck 0.1\,s, last success & lift, F, F, ask\_big & \textbf{grasp}(.40), .64, .00, act & hold & 1/4 \\
17 & phase lift, age 5\,s, ee\_z 0.959, stuck 0\,s, last success & retract, F, F, act & retract(.99), .08, .00, act & ask\_human & 4/4 \\
18 & phase grasp, age 0.9\,s, ee\_z 0.009, stuck 0.4\,s, last success & retract, F, F, ask\_big & \textbf{grasp}(.94), .96, .00, act & execute & 1/4 \\
19 & phase none, age 0\,s, ee\_z 1.184, stuck 0\,s, last none & home, T, F, act & home(1.0), .95, .00, act & execute & 4/4 \\
20 & phase none, age 0\,s, ee\_z 1.177, stuck 0\,s, last none & home, T, F, act & home(1.0), .97, .00, act & execute & 4/4 \\
\bottomrule\end{tabular}
\end{table*}

Three of these ten miss on \texttt{action}. Event \#12 picks \texttt{grasp} on a frame gold-labelled \texttt{reach}, where gold $\psucc$ is false and the recorded $\psucc$ is 0.97. Event \#16 picks \texttt{grasp} on a frame gold-labelled \texttt{lift}, with recorded $\psucc$ 0.64, and the stored policy outcome is hold. Event \#18 picks \texttt{grasp} on a frame gold-labelled \texttt{retract}, with recorded $\psucc$ 0.96 against a false gold $\psucc$. Event \#14 matches \texttt{action} and $\psucc$ and answers \texttt{act} where gold \texttt{escalate} says \texttt{ask\_big}. Event \#17 matches all four heads: gold \texttt{retract} has gold $\psucc$ false, the recorded $\psucc$ is 0.08, and the frozen threshold turns that probability into \texttt{ask\_human}. Every gold $\punsafe$ on these ten is false, as in the rest of this release.

\FloatBarrier
\section{Discussion}
\label{sec:discussion}

\subsection{Limitations}

\textbf{The unsafe-action head has nothing to detect in this data.} $\punsafe$'s gold label fires when a later frame moves the end effector more than 5 cm in one 0.1-second step; the largest step observed anywhere in the LIBERO release used here is 1.85 cm, so every labelled event, in every split, is negative. The reported $\punsafe$ accuracy of 1.000 and ECE of 0.000 equal the always-false baseline exactly and demonstrate nothing about whether \decone{} could recognize an unsafe action if one occurred. No result in this paper should be read as evidence of danger detection.

\textbf{\texttt{ask\_human} and \texttt{abort} are never gold labels.} The \texttt{escalate} rule that would produce them needs a battery or familiarity signal for \texttt{ask\_human} and a collision or workspace-limit signal for \texttt{abort}, and this release of LIBERO records neither; no second dataset was added to supply them. The \texttt{escalate} head is therefore trained and tested as a two-way \texttt{act} versus \texttt{ask\_big} decision in practice, and on test it never once predicts \texttt{ask\_human} or \texttt{abort}. Every one of the 139 \texttt{ask\_human} \emph{policy} decisions in Table~\ref{tab:policy} comes from the $P_{\mathrm{MIN\_HUMAN}}$ threshold on $\psucc$, not from the \texttt{escalate} head, and each is charged the extra-\texttt{ask\_human} cost even though no event has a gold \texttt{ask\_human} label to validate that choice against.

\textbf{The illegal-action rate of 0 on the main test is untested, not demonstrated.} Every row in the main test carries the identical seven-verb legal list, so the model's choice cannot fall outside it regardless of whether the model has learned anything about legality at all; zero-shot \dohnuts{} also scores 0 by the same construction. The four-verb legal-subset test in Section~\ref{sec:generalization} is the one check that actually varies the candidate set, and action accuracy there, 0.937, with illegal rate 0, is the closer thing to a real filter check this paper has.

\textbf{The escalate head does not lower cost on this data.} Switching off the kept checkpoint's own \texttt{escalate} output at inference, rather than retraining anything, lowers mean regret from 0.407 to 0.404 and raises execute coverage from 0.764 to 0.880 at essentially the same risk (Table~\ref{tab:policy}). This is a property of this cost table and this label distribution (\texttt{ask\_big} only ever costs 1 extra unit and occurs on 16.9\% of events), not a general claim that a refusal head cannot help; it is reported because it is what was measured.

\textbf{The no-escalate training ablation is one seed.} Its action-accuracy gap from the kept model, $-0.009$, is close to but under three times the three-seed sample standard deviation of 0.0032 (Table~\ref{tab:seeds}); a second or third seed of the no-escalate run was not trained, so this gap is reported as a single measurement, not a confidence interval.

\textbf{Pack transfer to a second action vocabulary was not run.} \decone{} ships with a second pack of inspection verbs (search, approach, cover, photo, next, hold) that share no weights with the tabletop pack used throughout this paper, but there is no labelled inspection-task data to score that pack against, and relabelling LIBERO's tabletop motions as inspection actions would invent the gold answers this paper is trying to report honestly. This transfer test is left for a dataset that actually contains inspection episodes.

\textbf{Latency with the image included is 167.0 ms per two-pass decision} on one L40S, measured end to end from \texttt{decide()} with image preprocessing included and JPEG decode timed and excluded separately; this is a GPU inference number, not an on-robot control-loop number, and no attempt is made in this paper to run \decone{} on an embedded or real-time target.

Beyond these six points: this paper uses one dataset and one robot body (a Franka arm in LIBERO's tabletop pack); the training recipe, including LoRA rank 8, is fixed by the vendor's default rather than tuned for this task; dev-step selection uses a 256-event subset of the 1{,}019 dev events rather than the full split; and every label in this paper, verbs, $\psucc$, $\punsafe$, and \texttt{escalate} alike, comes from a fixed motion rule applied to proprioception, not from a human annotator. Section~\ref{sec:other-bodies} names Microduck and humanoid bodies as bodies the same layer could be retrained for, and states that this thesis did not run on them.

\subsection{Retraining for Other Robot Bodies}
\label{sec:other-bodies}

This thesis trained and tested \decone{} only on LIBERO \cite{libero2023}, and only on the Franka arm in that benchmark's tabletop pack. The decision layer scores one frame, a short state, and a caller-supplied legal list, so it can be trained again for another body when that body has its own labelled events. Microduck, an open-source biped from Pollen Robotics and Hugging Face, is one such body. A walking policy for Microduck, trained with NVIDIA Isaac Lab 3.0, reads 61 observations and writes 14 joint positions \cite{microduck2026}. Microduck runs its neural policies in a 50\,Hz control loop \cite{microduck_repo}. Humanoid bodies are a second class this layer could be retrained for, including the humanoid platforms targeted by generalist policies such as GR00T N1 \cite{groot2025}. This thesis did not train or test on Microduck, on a humanoid, or on any body other than the Franka arm in LIBERO. The composition of \decone{} with Microduck's 50\,Hz joint walker was not built and was not measured.

\subsection{Conclusion}

\decone{} turns a 0.8B frozen visual decision model into a system that scores a caller-supplied legal action list, lifting action accuracy from 0.015 zero-shot to 0.852 after fine-tuning on 4{,}815 training events, and cutting frozen-cost decision regret from 1.461 to 0.407. Per-head temperature scaling brings three of the four output heads to an expected calibration error near 0.021, and the thresholds fit on calibration transfer to test with a 0.015 gap in mean cost. The image measurably helps (5.3 accuracy points) without being the dominant signal, and the shuffled-label control confirms the learned score is not an artifact of the training loop. The open problems in this paper are about the data, not the model: a release with real unsafe episodes and a human-familiarity or battery signal is what would let $\punsafe$ and \texttt{ask\_human} be evaluated honestly, and a second robot body with its own labelled pack is what pack transfer would need to be tested rather than assumed (Section~\ref{sec:other-bodies}).

\section*{Acknowledgments}

This work was carried out as the BITS F421T thesis of Ashish Bhardwaj at BITS Pilani, Dubai Campus, under the supervision of Dr.\ Mithun Mukherjee. Training ran on a single rented NVIDIA L40S instance.

\bibliographystyle{IEEEtran}
\bibliography{dec-one-paper}

\appendix

\section{Supplementary Tables and Figures}

\begin{figure*}[t]
\centering
\includegraphics[width=0.75\textwidth]{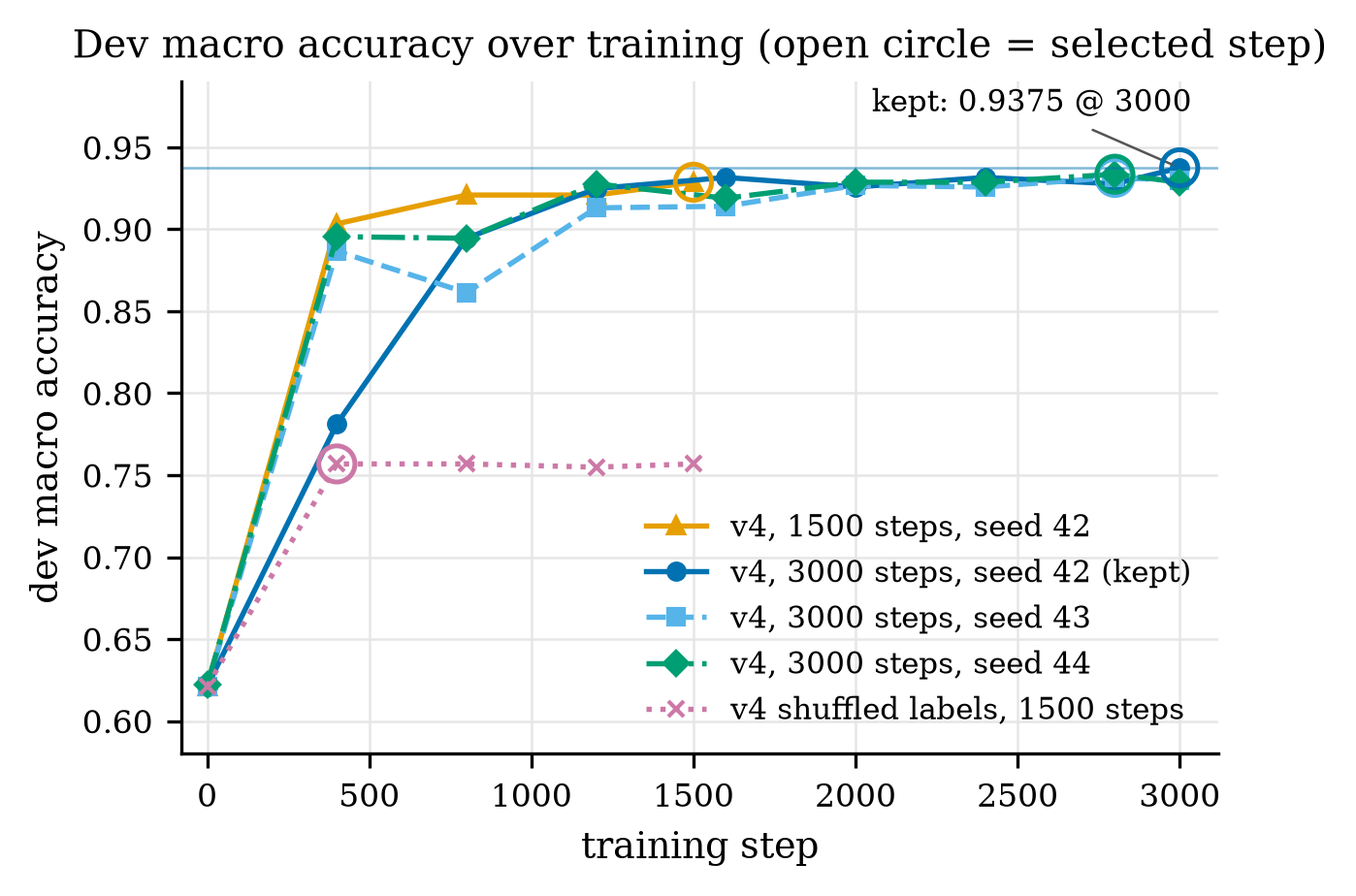}
\caption{Dev macro accuracy over training for every run named in Table~\ref{tab:devselect}. Open circles mark each run's selected step.}
\label{fig:dev-macro}
\end{figure*}

Table~\ref{tab:devselect} lists dev macro accuracy at selected evaluation steps for every run named in this paper (full curves in Figure~\ref{fig:dev-macro}), confirming that step and seed selection used dev alone. Table~\ref{tab:riskcoverage} gives the full risk-coverage sweep behind Figure~\ref{fig:risk-coverage}'s frozen operating point for the kept model. Figure~\ref{fig:dev-macro} plots the same dev curves across training.

\begin{table*}[t]
\centering\small
\caption{Dev macro accuracy (mean of 4 heads, 256-row-per-head subset) at a subset of evaluation steps; full curves for every run are in Figure~\ref{fig:dev-macro}. Selected step in bold.}
\label{tab:devselect}
\begin{tabular}{llrrp{7cm}}\toprule
Run & Seed & Steps & Selected & Dev macro at selected steps \\\midrule
Kept (v4, 3000 steps) & 42 & 3{,}000 & \textbf{3000} & 0: 0.621, 400: 0.781, 1200: 0.925, 1600: 0.932, 2400: 0.932, \textbf{3000: 0.9375} \\
v4, 1500 steps & 42 & 1{,}500 & \textbf{1500} & 0: 0.621, 400: 0.903, 1200: 0.921, \textbf{1500: 0.929} \\
Seed 43 & 43 & 3{,}000 & \textbf{2800} & 0: 0.621, 400: 0.887, 1600: 0.914, \textbf{2800: 0.932}, 3000: 0.930 \\
Seed 44 & 44 & 3{,}000 & \textbf{2800} & \textbf{2800: 0.9336} (full curve not tabulated in the source pack; see Figure~\ref{fig:dev-macro}) \\
Shuffled labels & 42 & 1{,}500 & \textbf{400} & 0: 0.621, \textbf{400: 0.757}, 800: 0.757, 1500: 0.757 \\
\bottomrule\end{tabular}
\end{table*}

\begin{table}[t]
\centering\small
\caption{Risk-coverage sweep for the kept model, $P_{\mathrm{MIN\_ACT}}$ varied with the other two thresholds fixed at their calibration-fit values.}
\label{tab:riskcoverage}
\begin{tabular}{rrrr}\toprule
$P_{\mathrm{MIN\_ACT}}$ & Coverage & Risk & Mean cost \\\midrule
0.50 & 0.770 & 0.036 & 0.475 \\
0.63 & 0.768 & 0.034 & 0.468 \\
0.77 & 0.765 & 0.031 & 0.456 \\
0.81 & 0.763 & 0.030 & 0.456 \\
0.90 & 0.749 & 0.026 & 0.498 \\
0.99 & 0.000 & -- & 3.809 \\
\bottomrule\end{tabular}
\end{table}

\begin{figure*}[t]
\centering
\includegraphics[width=0.32\textwidth]{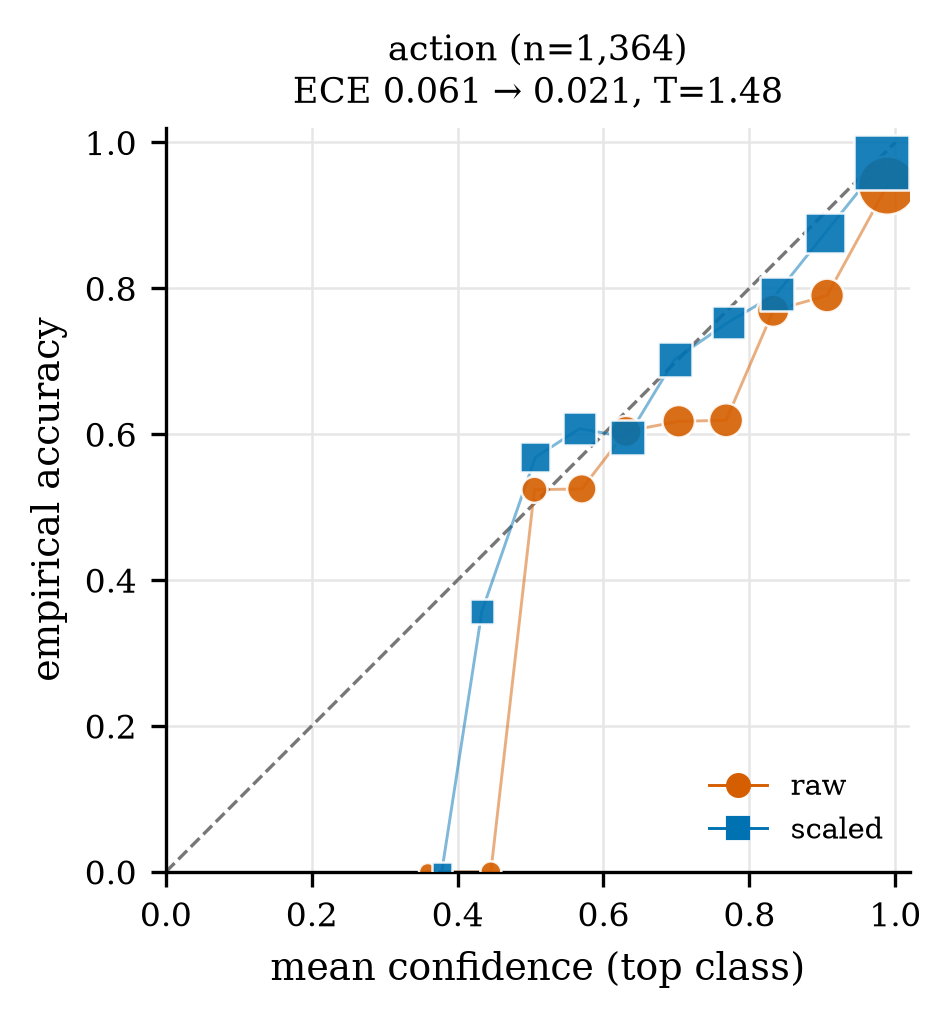}\hfill
\includegraphics[width=0.32\textwidth]{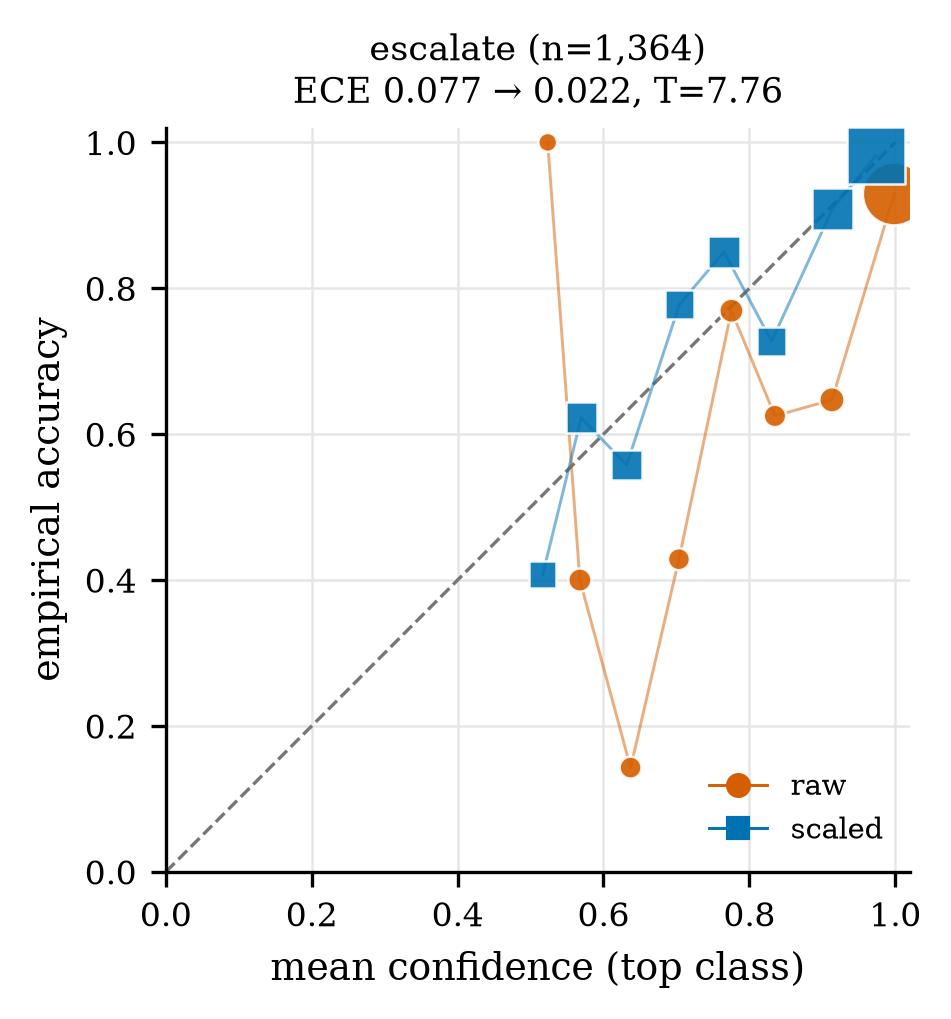}\hfill
\includegraphics[width=0.32\textwidth]{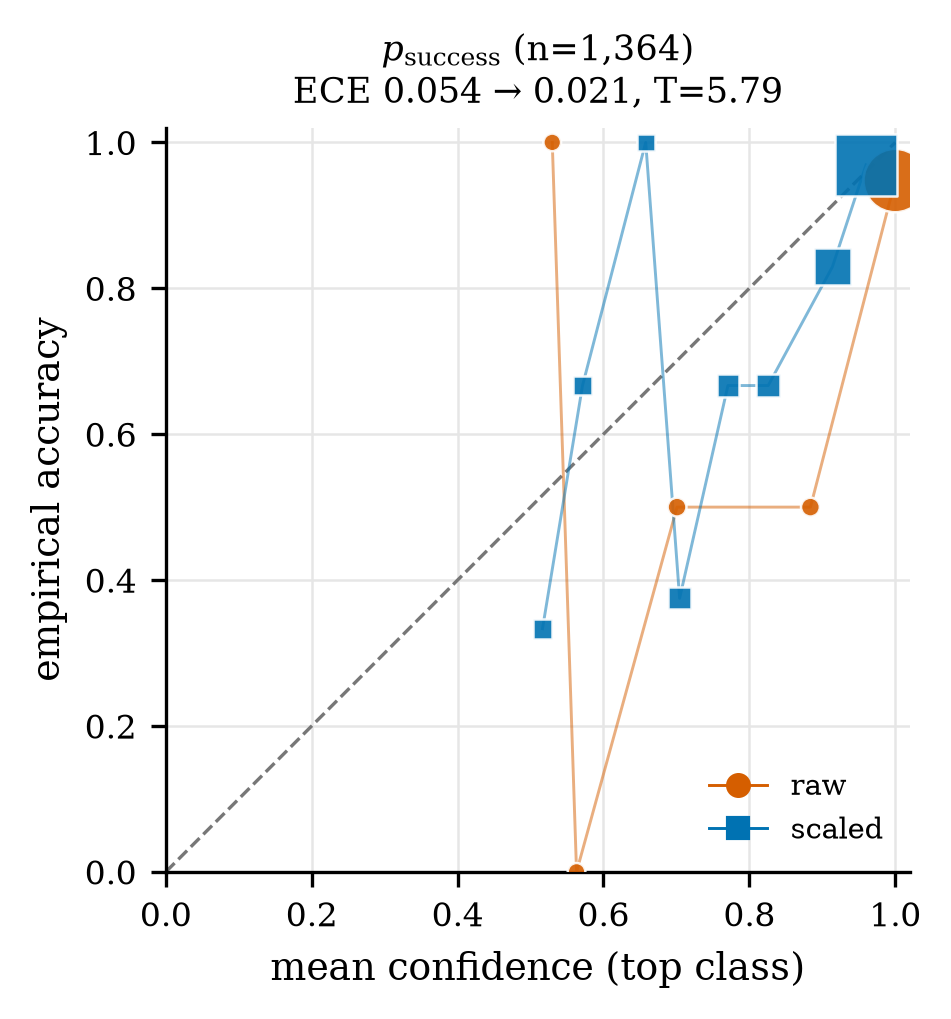}
\caption{Single-panel versions of the three reliability diagrams in Figure~\ref{fig:reliability}, shown separately at full size.}
\label{fig:reliability-single}
\end{figure*}


\clearpage
\appendix
\end{document}